%% file: main.tex
\documentclass[11pt]{article}

\usepackage[utf8]{inputenc}
\usepackage[T1]{fontenc}
\usepackage{lmodern}
\usepackage{inconsolata} %
\usepackage[margin=1in]{geometry}
\usepackage{setspace}
\usepackage{ragged2e} %
\usepackage{authblk}
\usepackage{graphicx}
\usepackage{subcaption}
\usepackage{amsmath, amssymb}
\usepackage{lineno}
\usepackage[colorlinks=true, linkcolor=blue!70!black, citecolor=black, urlcolor=black]{hyperref}
\usepackage[margin=1in]{geometry}
\usepackage{booktabs}
\usepackage{array}
\usepackage{caption}
\usepackage{listings}
\usepackage[table,x11names]{xcolor}
\usepackage[most]{tcolorbox}
\usepackage{graphicx}
\usepackage{float}
\usepackage{subcaption}
\usepackage{longtable}
\usepackage{booktabs,longtable,array,pdflscape}
\usepackage[normalem]{ulem}
\usepackage{caption}
\newcommand{\promptbox}[3]{%
	\refstepcounter{figure}%
	\phantomsection
	\label{#3}%
	\addcontentsline{lof}{figure}{\protect\numberline{\thefigure}{#1}}%
	\begin{tcolorbox}[%
		breakable,
		colback=gray!10,
		colframe=gray!50,
		title={Figure \thefigure: #1}
	]%
	\lstinputlisting{#2}%
	\end{tcolorbox}%
}

\usepackage[super,sort&compress]{natbib}
\setcitestyle{notesep={, },aysep={, }}

\usepackage{xcolor}

\definecolor{editdel}{HTML}{C2410C}
\definecolor{editadd}{HTML}{1D4ED8}
\newcommand{\edel}[1]{\textcolor{editdel}{\sout{#1}}\kern0.15em}
\newcommand{\eadd}[1]{\textcolor{editadd}{\textbf{#1}}}

\title{Fine-Grained Evaluation of AI Scribe Deployment Using Clinician Feedback and Edit Data}

\author[1,2]{Anwen~Huang}
\author[2]{Jessica~Dai}
\author[3]{Augusto~Garcia-Agundez}
\author[3]{Catherine~Nasrallah}
\author[3]{Sarah~J.~Pollet}
\author[4,$\dagger$]{Sara~G.~Murray}
\author[3]{Jinoos~Yazdany}
\author[2,5]{Irene~Y.~Chen}

\affil[1]{Department of Computer Science, University of California, Los Angeles}
\affil[2]{Department of Electrical Engineering and Computer Sciences, University of California, Berkeley}
\affil[3]{Department of Medicine, University of California, San Francisco}
\affil[4]{Johns Hopkins Medicine}
\affil[5]{Computational Precision Health, University of California, San Francisco}

\date{}

\begin{document}

\maketitle
{\let\thefootnote\relax\footnotetext{$^\dagger$Work performed while at the Department of Medicine, University of California, San Francisco.}}

\begin{abstract}
\input{sections/0-abstract}
\end{abstract}

\newpage
\section{Introduction}
\input{sections/1-introduction}

\section{Methods}
\label{sec:method}
\input{sections/2-methods}

\section{Results}
\input{sections/3-results}

\section{Discussion}
\input{sections/4-discussion}

\section*{Funding}
This work was supported by the Impact Monitoring Platform for AI in Clinical Care (IMPACC) and the National Institute of Arthritis and Musculoskeletal and Skin Diseases of the National Institutes of Health under award numbers K24AR074534 and P30AR070155. The content is solely the responsibility of the authors and does not necessarily represent the official views of the National Institutes of Health.

\newpage
\bibliographystyle{vancouver} %
\bibliography{references}    %

\newpage
\appendix
\input{sections/5-appendix}

\end{document}

%% file: sections/0-abstract.tex
\noindent\textbf{Background:}
AI scribes are widely deployed in health systems, but how their drafted notes differ from what clinicians intended, which we call discrepancies, remains understudied. Clinician \textit{feedback} provided at point-of-care is a direct but sparse and voluntary source of information for evaluation. An alternative data source is the \textit{edits} made by clinicians to AI-drafted notes, which is available at scale. 

\medskip
\noindent\textbf{Methods:}
We analyzed clinician feedback (483 texts) and edits (50,425 encounters, 37,592 edited) to AI-drafted notes at the University of California, San Francisco academic health center, from June 26, 2024 to October 8, 2025. For each source separately, we identified text features with a sparse autoencoder trained on text embeddings, followed by LLM interpretation of learned features. We annotated text features by content area, compared feedback with edits, and examined variation in edits within specialties.

\medskip
\noindent\textbf{Results:}
Several types of discrepancy appeared in both sources, though not always at similar rates: edits were related to exams, tests, and results substantially more than feedback was (49.3\% vs 10.0\% of encounters), whereas history and symptoms appeared at similar rates (47.1\% vs 48.0\%). Some discrepancies appeared mainly in one source and did not emerge from the other's text features; laterality corrections appeared in 5.9\% of edit explanations but formed no feedback text feature. Within specialties, clinicians had distinct editing profiles: edit text features identified clinicians beyond specialty and time in 26 of 48 specialty groups, and within-specialty variation between clinicians was substantial.

\medskip
\noindent\textbf{Conclusions:}
Clinician feedback and AI scribe edit data are complementary sources for evaluating deployed AI scribes. Embedding-based feature discovery enables scalable identification of discrepancies in both. Comparison of these discrepancies highlights distinct limitations in each source and text-feature distributions that varied by clinicians even within the same specialty, underscoring the importance of their combined, context-aware use for comprehensive evaluation. 

%% file: sections/1-introduction.tex
AI scribes have seen rapid, widespread deployment in healthcare,\cite{tierney2025ambient,wright2026enterprise} using large language models (LLMs) to convert conversational audio into clinical notes. They can reduce burnout, \cite{olson2025ambient,you2025ambient} documentation time, and electronic health record (EHR) burden,\cite{tierney2025ambient} but evaluations of deployed AI scribes have found transcription errors, omissions, attribution errors, and hallucinations.\cite{asgari2025framework,dai2025patient} Because clinical notes inform downstream clinical care, such errors can have significant consequences, but post-hoc manual review of every AI-generated clinical note is infeasible.\cite{chen2026aidriven}

Deployed AI scribes leave behind two signals that can be evaluated at scale. The first is clinician \textit{feedback}: optional free-text comments about individual encounters, entered in the application. Akin to a lightweight incident-reporting mechanism,\cite{dai2025aggregated} feedback relies on clinicians' judgment of what is worth flagging, making it informative but sparse. The second is clinician \textit{edits}: the changes clinicians make to the AI-drafted note. Edits are captured automatically for every encounter but do not indicate importance: reformatting a sentence and correcting a medication dose can involve the same number of changed words.

Prior work has examined these sources separately. Qualitative analyses have studied what clinicians edit in AI-drafted notes and why,\cite{guo2026edits,guo2026rationale} separate work has mined end-user feedback for patient-safety signals,\cite{dai2025patient} and edits have been proposed as a data source for monitoring.\cite{garcia2026framework} Edit rates show how much clinicians change but not what they change, and qualitative studies show what clinicians change but are often limited in scope; no work has characterized what clinicians correct at scale or compared the two sources directly. Understanding their similarities and differences has important implications for the monitoring of deployed AI scribe systems. We aimed to characterize what clinicians change in AI-drafted notes, as revealed by their feedback and their edits, and to compare the two sources overall and across clinicians. We use ``discrepancy'' to mean any difference between the AI draft and the note the clinician wanted, as shown by an edit or described in feedback; a discrepancy may reflect an error or a preference, which our data cannot distinguish.

Using roughly 50,000 encounters at the  University of California, San Francisco, we extract text features from each source with an unsupervised pipeline built on a sparse autoencoder,\cite{movva2025sparseautoencodershypothesisgeneration,bussmann2025matryoshka} annotate them by content area, and compare the sources overall and across clinicians.

%% file: sections/2-methods.tex
\subsection{Datasets}

We analyze two complementary datasets of clinician input on AI scribe notes at UCSF from June 26, 2024 to October 8, 2025, which were obtained in separate extracts with different inclusion criteria (Appendix \ref{app:data}).

\textit{In-app feedback data} (\textit{feedback}) is optional free-text feedback left by clinicians within the AI scribe application after each encounter, as note feedback or patient visit summary feedback. 

\textit{Clinical note edit data} (\textit{edits}) are pairs of the AI-drafted ("before") and clinician-edited ("after") text of each note section drafted by the AI scribe, for clinicians who met electronic health record activity criteria before and after adopting the AI scribe. 

Analysis of edit data was approved by the University of California, San Francisco Institutional Review Board (IRB \#25-43598) with a waiver of informed consent. Analysis of feedback data and clinician interviews was determined to be exempt (IRB \#25-43915).

\subsection{Identifying the Substance of Feedback and Edits}
\begin{figure}[htbp]
    \centering
    \includegraphics[width=\textwidth]{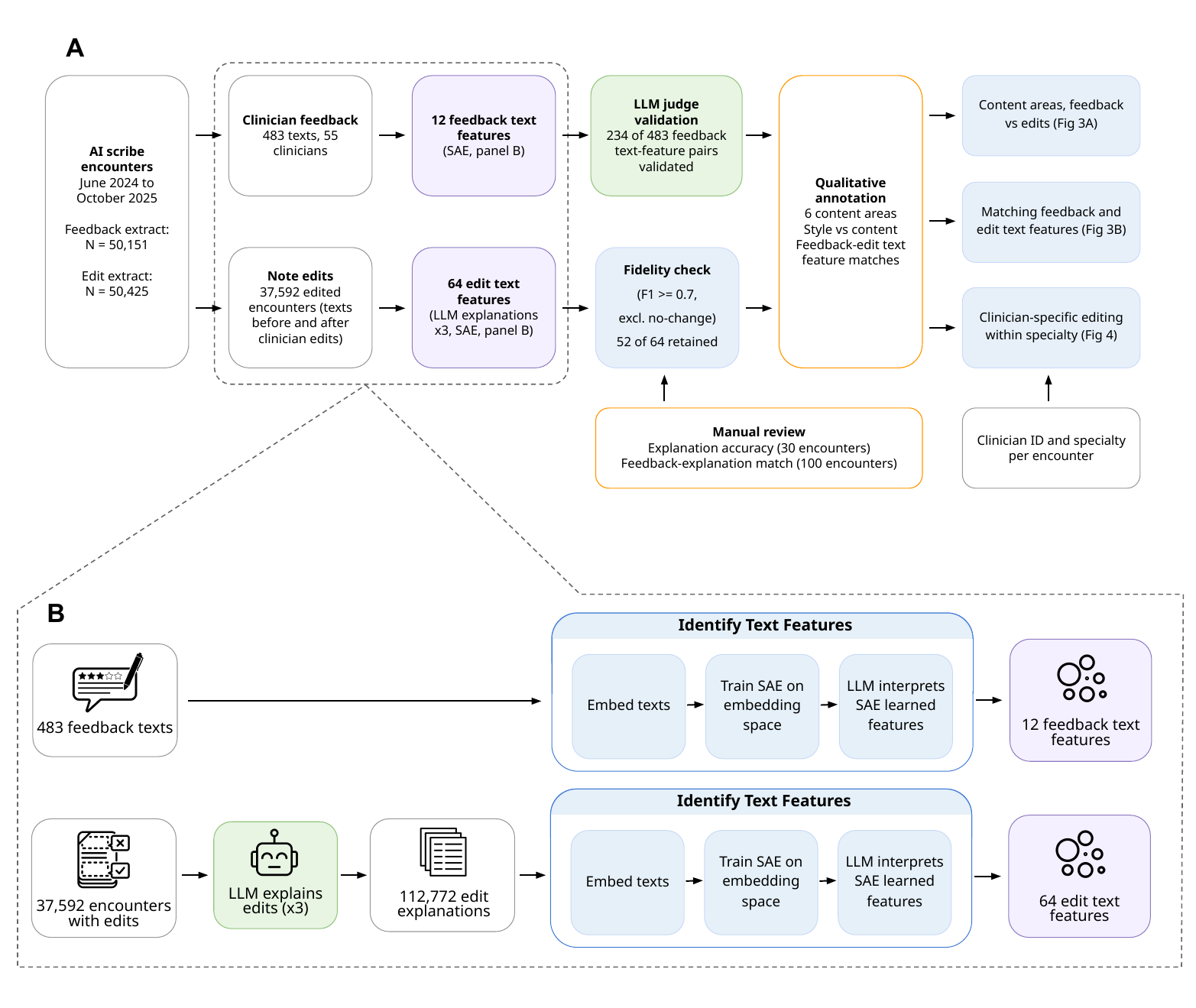}
    \caption{\textbf{Study Overview and Text-Feature Pipeline.} (A) Overview of the study. From AI scribe encounters between June 2024 and October 2025 (50,151 in the feedback extract and 50,425 in the edit extract; 49,754 in both), we analyzed two sources of clinician input: in-app feedback (483 texts from 55 clinicians) and edits to the AI-drafted note (37,592 edited encounters). Each source was summarized as text features with a sparse autoencoder (SAE): 12 feedback text features and 64 edit text features. An LLM judge assessed whether each feedback text--feature pair was accurate (234 of 483 pairs validated; each feedback text activated one feature). Edit text features were kept if their interpretation fit the explanations they fired on (F1 $\geq$ 0.7) and they described an actual change; 10 low-fidelity and 2 no-change features were removed, leaving 52 of 64. Manual review checked explanation accuracy (30 encounters) and agreement between feedback and explanations (100 encounters). The authors annotated each text feature by content area (six areas), as style or content, and matched feedback with edit text features; these annotations underlie Figure~\ref{fig:butterfly}. Linking encounters to clinician and specialty supports the clinician-level analysis in Figure~\ref{fig:clinician_analysis}. (B) Detail of the step in the dashed outline in (A). Feedback texts were embedded directly. Each edit was first described by an LLM three times (112,772 distinct explanations), and the explanations were embedded. For each source, an SAE was trained on the embeddings and an LLM interpreted each learned feature, giving 12 feedback and 64 edit text features.}
    \label{fig:pipeline}
\end{figure}

We extracted text features from each source with an unsupervised method and used domain expertise to interpret them (Figure~\ref{fig:pipeline}). 

\subsubsection{Explaining Edit Data}
\label{ssc:explanation}
We used GPT-5 to generate three short explanations of the apparent problems addressed by edits in each draft (prompts in Appendix \ref{app:prompts}; example in Figure \ref{fig:worked-example}). To check their accuracy, two annotators independently labeled the 90 explanations of 30 randomly sampled edited encounters as correct, partially correct, or incorrect.

\subsubsection{Global Text Feature Discovery}
\label{ssc:sae}

We applied an unsupervised embedding-based feature discovery method to clinician feedback texts and edit explanation texts separately.\cite{movva2025sparseautoencodershypothesisgeneration} 
Texts were embedded, a sparse autoencoder\cite{bussmann2025matryoshka} learned latent features from the embeddings (12 for feedback, 64 for edits), and an LLM described each feature from its highest-activating texts, giving interpretable ``text features.'' The fidelity of each description was measured as the F1 score between an LLM's judgments of whether sampled texts matched the description and the feature's actual activations; edit text features with F1 below 0.7 were excluded. Model and training details are in Appendix \ref{app:sae}. 

\subsubsection{Assigning Encounter-Level Text Features}
\label{ssc:sae-enc}
Because the feedback corpus was small, we directly annotated each feedback text for its activated features. Each feedback text activated one text feature. An LLM judge assessed whether the text matched the feature's description,\cite{zheng2023judging} and the pair was validated if a majority of three independent verdicts agreed; feedback percentages are of validated texts and the encounters containing them. 

An edited encounter was assigned a text feature if it was present in at least two of its three explanations, a majority vote over repeated samples analogous to self-consistency decoding, \cite{wang2023selfconsistency} and otherwise the highest summed activation. We excluded encounters whose only text features indicated no meaningful change or had low fidelity (Section \ref{sc:features_overview}). 

\subsubsection{Domain-Expert Input and Annotation}
\label{ssc:expert}
Three qualitative researchers experienced in healthcare inductively grouped the retained edit text features into broad content areas; one investigator then assigned the 12 feedback text features to the same areas, so that both sources were described with a common vocabulary. Text features not about note content were assigned to the ``Other'' content area.

Additionally, to interpret the severity of discrepancies, we interviewed four clinicians and asked them to rate the severity of different AI scribe errors (Appendix \ref{app:interviews}). 

\subsection{Dataset comparison}
\label{ssc:data_compare}
We matched feedback and edit text features by their descriptions: in \textit{direct} matches, the edit text feature was consistent with the correction described in feedback (e.g., corrected medication names and misnamed medications); in  \textit{partial} matches, the edit text feature described a related, narrower, or broader correction (rules in Appendix \ref{app:matching}). 
For each content area, we compared the percentage of feedback encounters (those with a validated feedback text) with a text feature in that area against the corresponding percentage of edited encounters. To test whether the two sources differed in content-area distribution while accounting for which clinicians wrote feedback, we compared the observed differences with 10,000 permutations in which feedback and edit labels were shuffled among each clinician's own encounters.

Two annotators also independently reviewed 100 randomly sampled encounters with both feedback and edits, judging whether the encounter's edit explanations captured its feedback.

\subsection{Clinician-Level Analysis}
Edits may reflect discrepancies in the AI draft that any clinician would correct, documentation needs specific to a specialty, or an individual clinician's habits and preferences. Differentiating these sources is necessary to avoid misinterpreting edit rates: a discrepancy concentrated in a few clinicians more likely reflects their preferences than AI scribe behaviors, yet can appear common overall if those clinicians have many encounters. 

We therefore compared each clinician with others who had the same specialty list (the set of all specialties recorded for them), in groups of at least two clinicians with at least five edited encounters each. A multinomial logistic regression, with 5-fold cross-validation within each group, predicted each encounter's clinician from its edit text features and calendar quarter (included because clinicians adopted the scribe at different times). We report the reduction in log-loss relative to quarter alone, in bits per encounter, tested against 200 permutations of clinician labels within group and quarter with Benjamini--Hochberg correction across groups. 
We use a random-effects model of clinicians' text feature rates, with each clinician's binomial sampling variance fixed, to estimate the share of between-clinician variance due to specialty. 
Additional per-clinician analysis is
described in Appendix \ref{app:clinician}.

\subsection{Statistical Analysis}
No formal sample size calculation was performed for this retrospective analysis. Missing data were rare (at most 1.5\% of encounters) and handled by complete-case analysis; details of missing data and statistical tests are in Appendix \ref{app:stats}.

%% file: sections/3-results.tex
\subsection{Data Overview}
\begin{figure}[htbp]
    \centering
    \includegraphics[width=\textwidth]{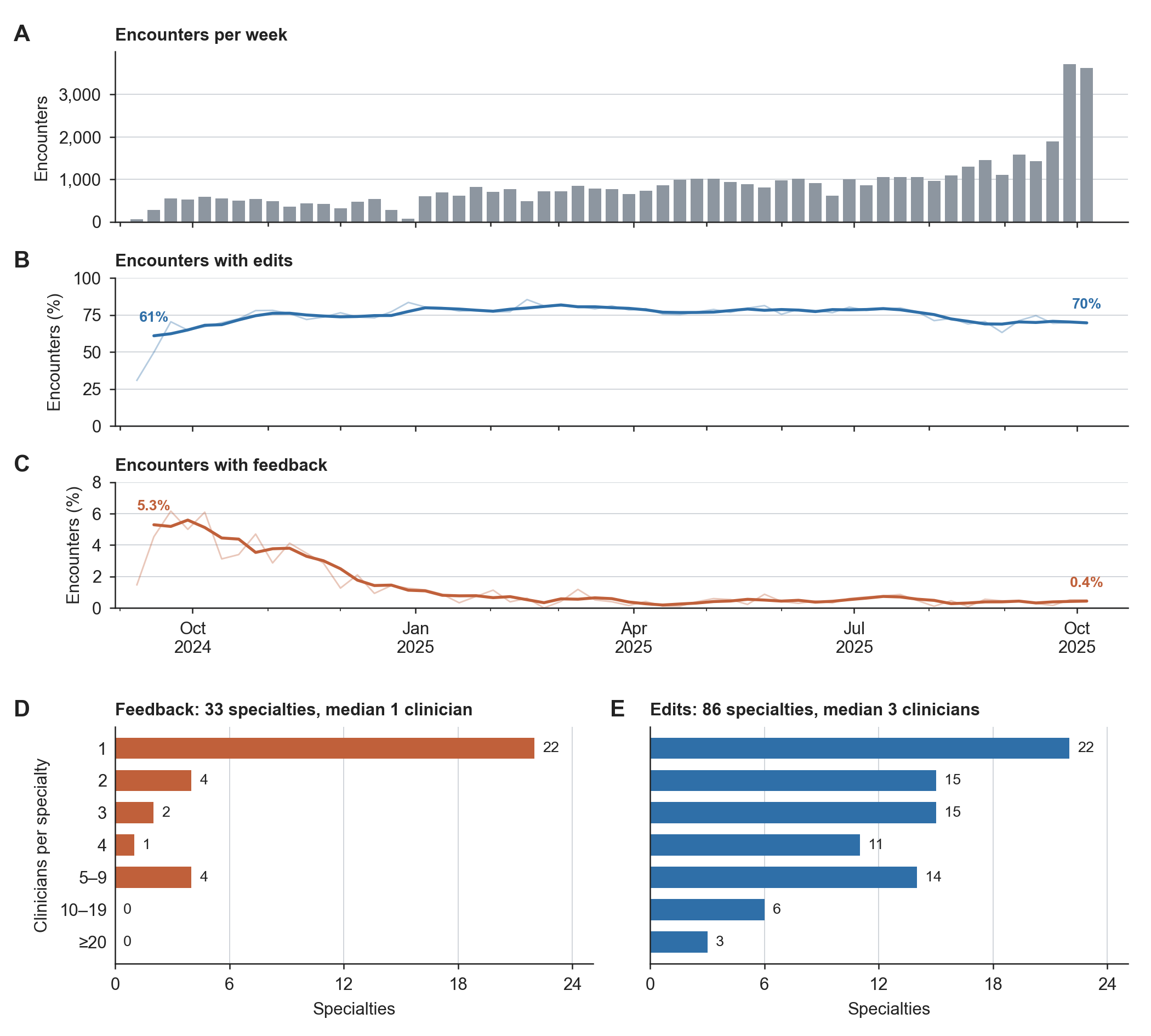}
    \caption{\textbf{Encounters, Edits, and Feedback over Time, and Clinicians per Specialty.} (A) Number of AI scribe encounters per week in the feedback extract (weeks ending Wednesday) (N=50,151). (B) Percentage of encounters in the edit extract each week in which the clinician edited the AI-drafted note (N=50,425). (C) Percentage of encounters in the feedback extract each week with in-app clinician feedback; note the different y-axis scale. Lines show 4-week rolling percentages; faint lines show each week. Weeks before September 5, 2024 each had fewer than 25 encounters and are not shown; their 42 encounters are included in N. (D, E) Number of distinct clinicians per specialty, for specialties with any feedback (D) or edited (E) encounters with a recorded specialty; a clinician is counted in every specialty listed on their encounters.}
\label{fig:data_overview}
\end{figure}

From June 26, 2024 to October 8, 2025, the feedback extract contained 50,151 AI scribe encounters across 465 clinicians from 89 specialties (Figure~\ref{fig:data_overview}), and the edit extract contained 50,425 encounters; 49,754 were in both (99.2\% of the feedback extract; Appendix \ref{app:data}). There were 483 feedback texts across 453 encounters (0.90\% of the feedback extract) from 55 clinicians, of whom three wrote 52.6\% of the texts and one wrote 33.5\%. In the edit extract, 37,592 encounters (74.6\%) from 407 clinicians had at least one edited section. Most specialties had few clinicians: 22 of the 33 specialties with feedback and 22 of the 86 with edits had a single clinician (median 1 and 3 clinicians per specialty, respectively), so specialty differences largely reflect individual clinicians.

\subsection{Text Features and Content Areas Identified}
\label{sc:features_overview}
We identified 12 text features from feedback texts and 64 from edit explanations (Table~\ref{tab:text_features}; full lists in Appendices \ref{app:feedback-themes} and \ref{app:edit-themes}). The LLM judge validated the text feature assigned to 234 of 483 feedback texts (48.4\%). Two edit text features described no meaningful change and 10 fell below the fidelity threshold; we removed the 3,207 encounters with only these text features, leaving 52 edit text features and 34,385 edited encounters. 

Qualitative review of these 52 text features yielded six content areas: \textit{history and symptoms}; \textit{diagnoses and assessment}; \textit{medications}; \textit{exams, tests, and results}; \textit{plans and follow-up}; and \textit{patient, encounter, and administrative context}. Feedback text features were mostly broad (e.g., \textit{missing details in HPI}), with several specific to sleep medicine, the specialty of the clinician who wrote the most feedback. In contrast, edit text features spanned a wider range of content, including more specialty-specific topics (e.g., \textit{musculoskeletal complaint documentation}, \textit{dermatological diagnosis correction}); three concerned style and administrative changes rather than clinical content.

\subsubsection{Manual validation and domain-expert input}
\label{subsec:manual-results}
Of 180 manual labels of edit explanations (90 explanations, two annotators), 92.8\% were deemed correct, 2.8\% partially correct, and 4.4\% incorrect. Annotators agreed on 89 of 90 explanations. In interviews ($n = 4$), clinicians rated incorrect medication information and inaccurate assessment and plan content as the most serious discrepancies, and laterality errors and misattribution of information as moderate to high severity; formatting and section-placement problems were rated least serious, and minor omissions from the HPI were considered low severity unless they changed management (Appendix \ref{app:interviews}).

\input{table1_text_features}

\subsection{Comparing Feedback and Edit Data}
\begin{figure}[htbp]
    \centering
    \includegraphics[width=\textwidth]{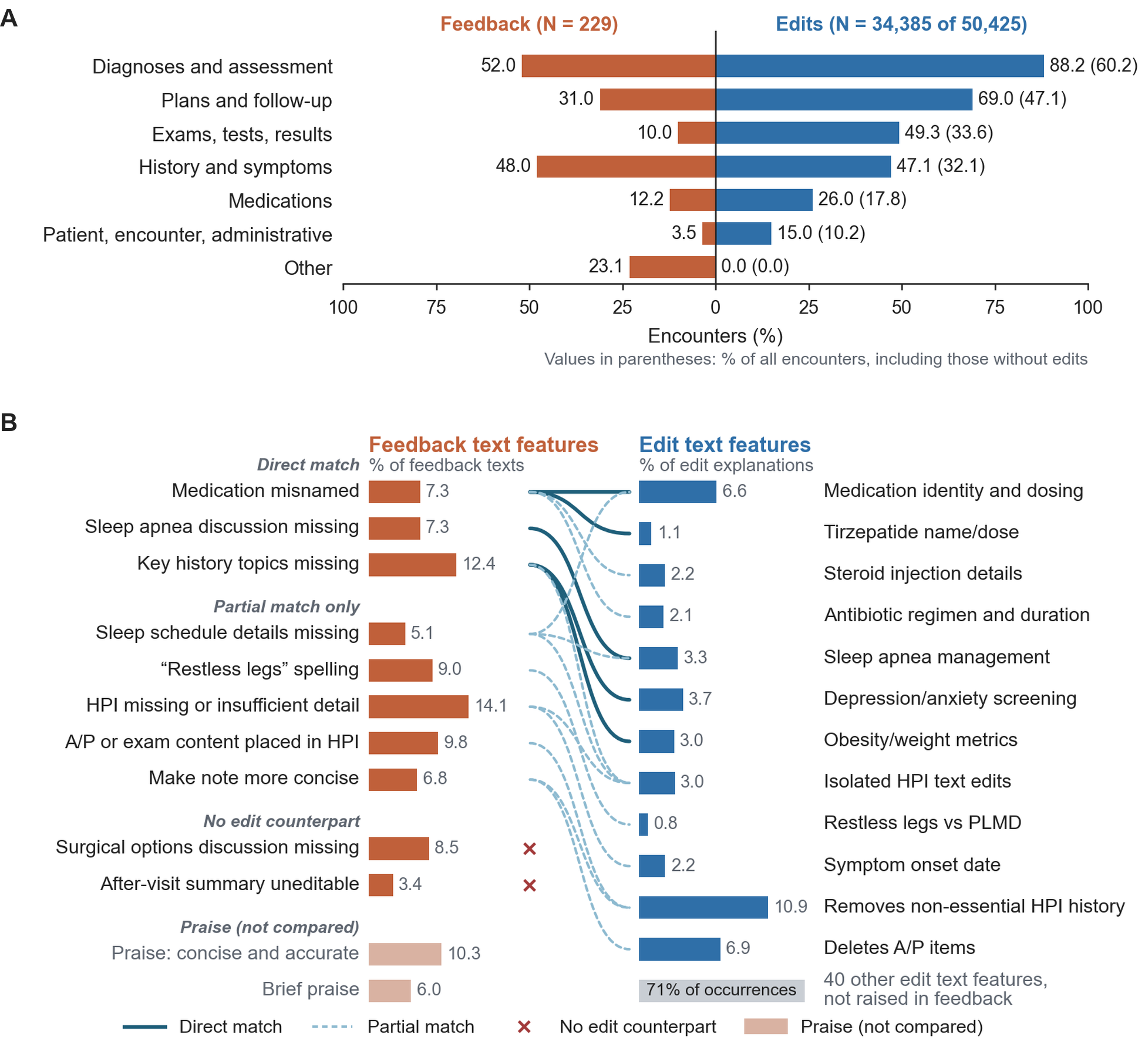}
    \caption{\textbf{Content Areas and Text Features in Clinician Feedback and Note Edits.} (A) Percentage of feedback encounters with validated text features (left; N=229) and edited encounters (right; N=34,385) in which at least one text feature annotated to each content area was present. Values in parentheses give the percentage of all 50,425 encounters in the edit cohort, including those without edits. Encounters can involve multiple content areas, so percentages do not sum to 100. Edit text features were counted when present in at least two of an encounter's three explanation runs (otherwise the encounter's highest-activation text feature). Two edit text features indicating no meaningful change and 10 with F1 < 0.7 against 50 randomly sampled explanations were excluded, and encounters whose only edit text features were among these were removed (N=3,207). ``Other'' denotes feedback with only text features that carry no content-area tag (e.g., praise or formatting). Feedback and edit distributions differed (P < 0.001, within-clinician permutation test), in every area except history and symptoms. (B) Matching of feedback and edit text features. Feedback text features (left; percentage of validated feedback texts) are linked to edit text features describing the same documentation problem (right; percentage of edit explanations); solid lines are direct matches and dashed lines partial matches. The 40 edit text features with no feedback counterpart are summarized at bottom right as their share of all edit text-feature occurrences.}
    \label{fig:butterfly}
\end{figure}

Feedback and edits differed in which parts of the note they concerned (Figure~\ref{fig:butterfly}A); moreover, feedback did not concentrate on the discrepancies that interviewees considered most serious. \textit{Diagnoses and assessment} (52.0\% of feedback encounters vs.\ 88.2\% of edited encounters), \textit{plans and follow-up} (31.0\% vs.\ 69.0\%), and \textit{medications} (12.2\% vs.\ 26.0\%) were rated among the most serious discrepancy areas, but appeared in feedback at about half their edit rate. The gap was largest for \textit{exams, tests, and results} (10.0\% vs.\ 49.3\%), an area that includes laterality errors. In contrast, \textit{history and symptoms}, rated low severity, appeared at similar rates in both sources (48.0\% vs.\ 47.1\%): ``missing or insufficiently detailed HPI'' was the most common feedback text feature (14.1\% of validated feedback texts), and ``A/P or exam content placed in the HPI,'' a section-placement problem rated least serious, was the third most common non-praise feedback text feature (9.8\%). The distributions differed with clinicians held fixed ($P < 0.001$; Table \ref{tab:area-test}), in every content area except history and symptoms ($q = 0.93$).

Eight of the 12 feedback text features had an edit counterpart (3 direct, 5 partial; Figure~\ref{fig:butterfly}B), such as ``incorrectly named medications'' (7.3\% of validated feedback texts; 6.6\% of edit explanations). Of the four without a counterpart, two were praise (16.2\%), which describes no change to the draft and so cannot appear in edits, and two described discrepancies (12.0\%): ``missing or incorrect discussion of surgical options'' (8.5\%) and ``uneditable sections'' (3.4\%), a limitation of the interface rather than of the generated draft. 
Conversely, only 12 of the 52 edit text features had a feedback counterpart, together accounting for 29.1\% of edit text-feature occurrences. Edit text features without a counterpart included ``incorrect laterality in physical exam findings'' (5.9\% of edit explanations) and ``incorrect cancer staging and therapy'' (2.8\%), areas that include errors which interviewees considered consequential.

Within the same encounter, edit explanations typically described more changes than the clinician's feedback raised (Figure \ref{fig:worked-example}). In a manual review of 100 encounters with both feedback and edits, at least one annotator judged the feedback to be positive or not derivable from the edits in 52; in 36 of the remaining 48 (75.0\%), both annotators agreed that the edit explanations captured the feedback.

\subsection{Clinician-Level Findings}
\label{sc:clinician_analysis}
\begin{figure}[H]
    \centering
    \includegraphics[height=0.78\textheight,keepaspectratio]{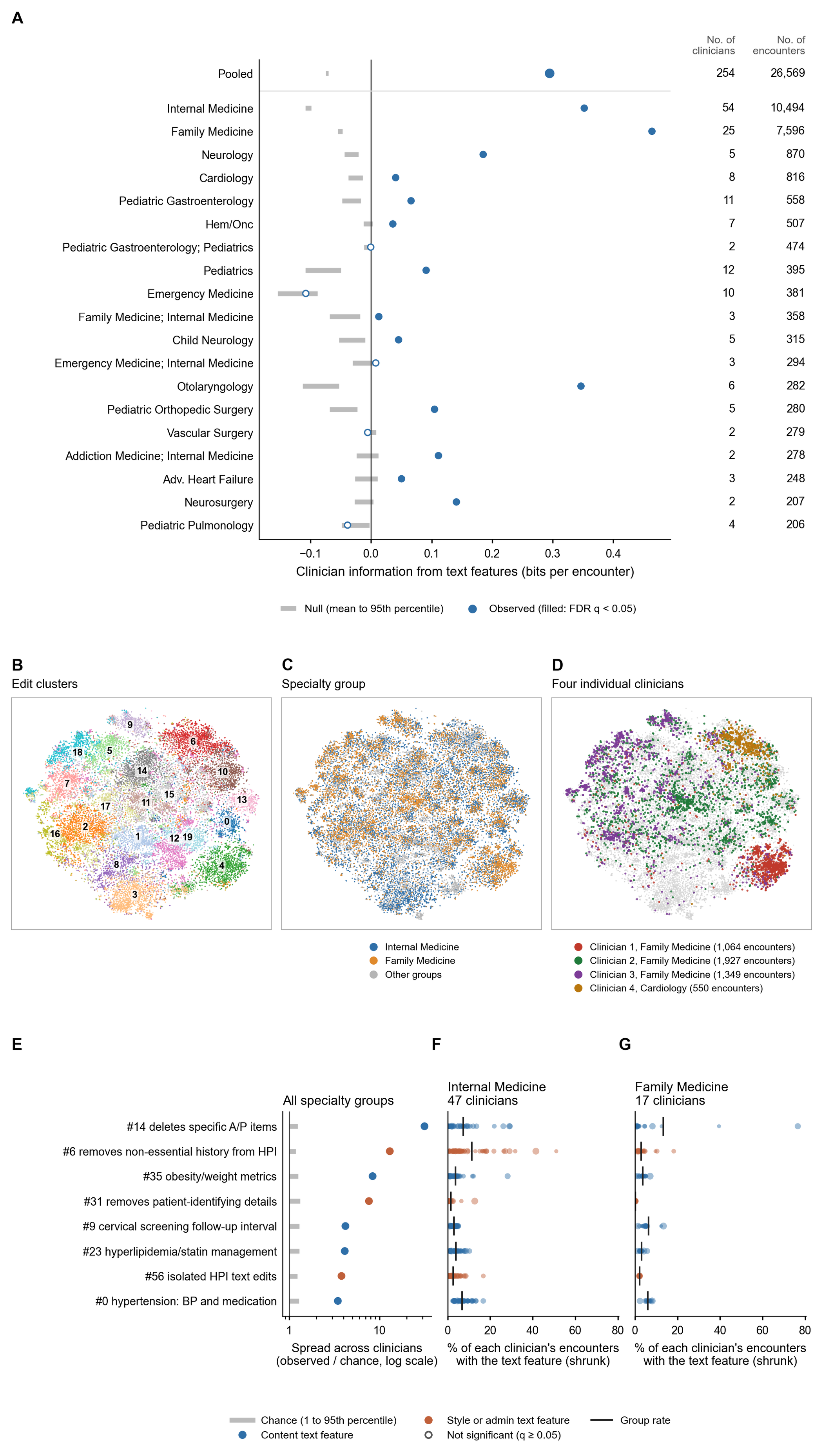}
        \caption{\textbf{Clinician-Specific Editing within Specialty Groups.}
(A) Information about the clinician gained from the 52 edit text features beyond calendar quarter (bits per encounter), pooled and for specialty groups with $\geq$200 edited encounters. Gray bars, chance (mean to 95th percentile of permutations); filled dots, $q<0.05$.
t-SNE map of edited encounters (N=26,569) placed by similarity of their edit explanations, colored by $k$-means cluster (B), specialty group (C), and four individual clinicians (D).
(E) The 8 text features varying most across clinicians within specialty groups (observed/chance spread, log scale). (F, G) Each clinician's shrunk rate of these text features in Internal Medicine (F) and Family Medicine (G), among clinicians with at least 20 encounters; vertical lines, group rate. Orange, style or administrative; blue, content. Full versions of panel A and panels E--G are in Figures S4 and S5.}
\label{fig:clinician_analysis}
\end{figure}

Within the 48 specialty groups (254 clinicians, 26,569 encounters, with Internal Medicine and Family Medicine comprising 68\% of encounters), edit text features identified the clinician beyond specialty and calendar quarter (0.30 bits per encounter, $P = 0.005$; significant in 26 of 48 groups; Figure~\ref{fig:clinician_analysis}), and 48 of 54 Internal Medicine and 19 of 25 Family Medicine clinicians had a positive gain. Of this gain, 85\% remained without the three style and administrative text features. Specialty accounted for a median of 66\% of between-clinician variation in text feature rates: text features about clinical topics, such as musculoskeletal and dermatology findings, were almost entirely specialty-driven (specialty share 97--98\%), whereas the style and administrative text features were among the most unevenly used by clinicians of the same specialty (2nd, 4th, and 7th of 44 by dispersion). Clustering of edit explanations and per-clinician tests yielded results consistent with these findings (Appendix \ref{app:clinician}).

%% file: table1_text_features.tex
\begin{landscape}
\setstretch{1}%
\footnotesize
\begin{longtable}{@{}>{\sffamily\raggedright\arraybackslash\leftskip=1em}p{0.38\linewidth}>{\sffamily\raggedright\arraybackslash}p{0.39\linewidth}>{\raggedright\arraybackslash}p{0.14\linewidth}r@{}}
\caption{Text Features Identified from Clinician Feedback and Clinician Edits.*}\label{tab:text_features}\\
\toprule
\rmfamily\leftskip=0pt Text Feature & \rmfamily Example\textsuperscript{\S} & Other Content Areas & \shortstack[r]{\% of\\Texts}\\
\midrule
\endfirsthead
\caption[]{(continued)}\\
\toprule
\rmfamily\leftskip=0pt Text Feature & \rmfamily Example\textsuperscript{\S} & Other Content Areas & \shortstack[r]{\% of\\Texts}\\
\midrule
\endhead
\noalign{\vskip\dimexpr-0.5pt-\aboverulesep\relax}\midrule\multicolumn{4}{r@{}}{\textit{Continued on next page}}\\
\endfoot
\bottomrule
\endlastfoot
\multicolumn{4}{@{}l}{\textbf{A. Clinician feedback: all 12 text features (234 of 483 feedback texts validated by an LLM judge)\textsuperscript{\dag}}}\\*
\addlinespace[3pt]\multicolumn{4}{@{}l}{\textit{History and symptoms}}\\*
Complains that the HPI is missing/insufficient detail or inaccurate (key history elements omitted or disorganized) & ``Confused mom's migraine history with his history.'' & --- & 14.1\\*\arrayrulecolor{black!18}\specialrule{0.4pt}{3pt}{3pt}\arrayrulecolor{black}
Missing or incorrectly summarized key patient history/problem topics from the conversation (e.g., anxiety/panic, BMI/HIV, birth history, diet/long COVID) in the note & ``There was no summary about anxiety and panic attacks even though that was a big portion of the conversation.'' & \textit{Diagnoses and assessment} & 12.4\\*\addlinespace[4pt]\noalign{\nobreak{\color{black!50}\hrule height 0.5pt}\penalty-51}
\multicolumn{4}{@{}l}{\textit{Medications}}\\*
Corrects an incorrectly named or misspelled medication/oncology drug (explicitly stating `X not Y') & ``lazertinib (LAZCLUDE) not losartanib'' & --- & 7.3\\*\addlinespace[4pt]\noalign{\nobreak{\color{black!50}\hrule height 0.5pt}\penalty-51}
\multicolumn{4}{@{}l}{\textit{Exams, tests, and results}}\\*
Complains that HPI incorrectly contains Assessment/Plan and/or Physical Exam content (sections mixed into HPI) & ``it combined pre-charting into an HPI that is more of a mash of HPI+PEx+AP'' & \textit{History and symptoms; diagnoses and assessment; plans and follow-up} & 9.8\\*\addlinespace[4pt]\noalign{\nobreak{\color{black!50}\hrule height 0.5pt}\penalty-51}
\multicolumn{4}{@{}l}{\textit{Diagnoses and assessment}}\\*
Feedback about correctly writing `Restless Legs syndrome' with the plural `Legs' (including the `s') / correcting RLS expansion & ``Restless LegS syndrome-{}-please add ``s'''' & --- & 9.0\\*\arrayrulecolor{black!18}\specialrule{0.4pt}{3pt}{3pt}\arrayrulecolor{black}
Feedback notes missing or incorrectly documented obstructive sleep apnea (OSA)/sleep apnea discussion, especially absent from the A\&P section & ``We talked about possible sleep apnea and irregular menstrual cycles but this was not included in the A/P section.'' & \textit{History and symptoms; plans and follow-up} & 7.3\\*\arrayrulecolor{black!18}\specialrule{0.4pt}{3pt}{3pt}\arrayrulecolor{black}
Feedback about missing or insufficiently detailed sleep schedule information (sleep/wake times, time in bed, melatonin taper timing) in the note/A\&P & ``Great job wtih A\& P but again it completely missed the sleep and wake times that you see I hand-typed in detailed so it was a major part of the discussion.'' & \textit{History and symptoms; medications; plans and follow-up} & 5.1\\*\addlinespace[4pt]\noalign{\nobreak{\color{black!50}\hrule height 0.5pt}\penalty-51}
\multicolumn{4}{@{}l}{\textit{Plans and follow-up}}\\*
Missing or incorrectly transcribed discussion of surgical options and their risks/benefits (including alternatives like no surgery and timing/age considerations) & ``Our complex discussion of the 3 surgical options and the very specific risks benefits differences between them -{}- not there! Also doesn't describe how I do the surgery different than their previous surgeon for their older son. Also no discussion transcribed on age of surgery!'' & \textit{Diagnoses and assessment} & 8.5\\*\addlinespace[4pt]\noalign{\nobreak{\color{black!50}\hrule height 0.5pt}\penalty-51}
\multicolumn{4}{@{}l}{\textit{Patient, encounter, and administrative context}}\\*
Complains that the after-visit summary/patient instructions are locked or uneditable, preventing correction of errors & ``There was misspelling of MD name. Since the After visit summary is locked I am unable to correct it for patient and MD.'' & --- & 3.4\\*\addlinespace[4pt]\noalign{\nobreak{\color{black!50}\hrule height 0.5pt}\penalty-51}
\multicolumn{4}{@{}l}{\textit{Other}}\\*
Praises the note as concise and accurate with minimal or no edits needed & ``accurate concise complete'' & --- & 10.3\\*\arrayrulecolor{black!18}\specialrule{0.4pt}{3pt}{3pt}\arrayrulecolor{black}
Requests for note formatting/style changes to be more concise (e.g., less wordy, bullet points/tables/templates) rather than content accuracy corrections & ``too wordy. I prefer bulletted instructions.'' & --- & 6.8\\*\arrayrulecolor{black!18}\specialrule{0.4pt}{3pt}{3pt}\arrayrulecolor{black}
Brief praise-only feedback (e.g., `Great job', `Excellent', `Outstanding') without any critique or requested corrections & ``Excellent job with complicated assessment.'' & --- & 6.0\\*\addlinespace[4pt]
\addlinespace[4pt]\cmidrule(l{0pt}r{0pt}){1-4}
\multicolumn{4}{@{}l}{\textbf{B. Clinician edits: 2 text features per content area, of 52 retained (112,772 edit explanations)\textsuperscript{\ddag}}}\\*
\addlinespace[3pt]\multicolumn{4}{@{}l}{\textit{History and symptoms}}\\*
Removes nonessential demographic or past medical history details specifically from the HPI to streamline/focus it on current symptoms (often shifting history out of HPI) & HPI: "The \edel{patient, with a history of diabetes and breast cancer,}\eadd{patient} presents with complaints of leg swelling and pain. The swelling started around \ldots{} & \textit{Diagnoses and assessment; patient, encounter, and administrative context} & 10.9\\*\arrayrulecolor{black!18}\specialrule{0.4pt}{3pt}{3pt}\arrayrulecolor{black}
Adds or corrects a specific date/timeframe for symptom or event onset (temporal detail clarification) & \ldots{} March 2022, which appeared unchanged from 2020. A CT scan in December \eadd{2024} revealed an increase in size and number of nodules, initially discovered during \ldots{} & --- & 2.2\\*\addlinespace[4pt]\noalign{\nobreak{\color{black!50}\hrule height 0.5pt}\penalty-51}
\multicolumn{4}{@{}l}{\textit{Medications}}\\*
Corrects or clarifies medication identity and dosing/dispensing instructions (drug name, strength, frequency, quantity) without changing the overall treatment plan & \ldots{} condition worsens or does not improve. Hormone Replacement Therapy Adjustment Currently on \edel{Climera}\eadd{Vivelle} patch 0.025 mg/day once per week. Reports increased hot flashes. Discussed switching \ldots{} & --- & 6.6\\*\arrayrulecolor{black!18}\specialrule{0.4pt}{3pt}{3pt}\arrayrulecolor{black}
Adds or clarifies the specific antibiotic regimen (named antibiotic and explicit duration/total course) in the treatment plan & \ldots{} with redness, and the right ear also shows external irritation. - Prescribe \edel{oral}\eadd{augmentin} \edel{antibiotics}\eadd{x 10 days} for ear infection. - Prescribe \edel{antibiotic and steroid ear}\eadd{cipro-dex} drops for the right ear. - Advise use of Flonase nasal spray \ldots{} & \textit{Plans and follow-up} & 2.1\\*\addlinespace[4pt]\noalign{\nobreak{\color{black!50}\hrule height 0.5pt}\penalty-51}
\multicolumn{4}{@{}l}{\textit{Exams, tests, and results}}\\*
Adds or corrects laterality/anatomic localization details in exam/imaging/procedure descriptions (e.g., bilateral/right/left, specific quadrant/location) to make findings more precise & \ldots{} placement. Uterine walls and IUD shadow observed. Ovaries visualized with multiple follicles \edel{appearing as anechoic structures due to fluid sacs.}\eadd{bilaterally} & \textit{Diagnoses and assessment} & 5.9\\*\arrayrulecolor{black!18}\specialrule{0.4pt}{3pt}{3pt}\arrayrulecolor{black}
Adds missing or corrects inaccurate physical exam/vital sign documentation (e.g., detailed exam descriptors, full BP values, laterality/grading of edema) without changing the overall diagnosis/treatment plan & pex: ``VITALS: BP \edel{140/90} \eadd{151/81} HEENT: Redness at outer corner of left eye.'' & \textit{History and symptoms} & 4.3\\*\addlinespace[4pt]\noalign{\nobreak{\color{black!50}\hrule height 0.5pt}\penalty-51}
\multicolumn{4}{@{}l}{\textit{Diagnoses and assessment}}\\*
Edits focus on musculoskeletal (knee/shoulder) complaint documentation---adding or correcting orthopedic exam/imaging findings and refining the differential/plan for joint injury or pain & Knee pain, \eadd{anterior medial, right} \eadd{Ddx includes patellofemoral pain, perhaps with maltracking due to tight hip external rotators, chondromalacia patella. }\ldots{}Right hip tightness \eadd{in external rotation (unable to perform FABER)} potentially contributing to knee pain\ldots{} & \textit{Exams, tests, and results; plans and follow-up} & 8.1\\*\arrayrulecolor{black!18}\specialrule{0.4pt}{3pt}{3pt}\arrayrulecolor{black}
Refines or corrects a dermatologic diagnosis label (rash/eczema/dermatitis/hyperkeratosis) by adding diagnostic specificity or distribution details without changing the core management plan & \edel{Eczema}\eadd{Rash} Chronic rash on the\eadd{ anterior} right leg, present for about a year, with recent spread. & --- & 4.9\\*\addlinespace[4pt]\noalign{\nobreak{\color{black!50}\hrule height 0.5pt}\penalty-51}
\multicolumn{4}{@{}l}{\textit{Plans and follow-up}}\\*
Adds detailed cardiology-specific diagnostic clarification (arrhythmia/heart failure/structural heart disease) including cardiac imaging findings (echo/CTA/TTE) and related follow-up testing plans & Congestive Heart Failure \eadd{HFmrEF. New York Heart Association Class II-III. }Recent hospitalization for shortness of breath. Improved but still experiencing dyspnea on \ldots{} Apixaban 5mg twice daily, Metoprolol Tartrate 25mg nightly, and Amiodarone 200mg nightly. \eadd{Dilated Aortic Root - 5.0 and ascending aorta 3.7. Asymptomatic with HTN at target on beta-blockers. Will monitor at 6 months and consider CT surgical evaluation at 5.5 cm. Patient is scheduled to have CT chest for metastasis evaluation which will also measure Aortic dimensions} & \textit{Exams, tests, and results; diagnoses and assessment} & 7.6\\*\arrayrulecolor{black!18}\specialrule{0.4pt}{3pt}{3pt}\arrayrulecolor{black}
Deletes multiple specific assessment/plan items so the after note is reduced to only generic health maintenance/follow-up (removal of detailed treatment plans, referrals, tests, or orders) & pba: ``\edel{Right hand mole Mole on right hand increased in size and raised}\ldots{}\edel{Ulcerative colitis Ulcerative colitis well-controlled with mesalamine} General Health Maintenance: Due for vaccinations and routine blood work.'' & \textit{Diagnoses and assessment} & 6.9\\*\addlinespace[4pt]\noalign{\nobreak{\color{black!50}\hrule height 0.5pt}\penalty-51}
\multicolumn{4}{@{}l}{\textit{Patient, encounter, and administrative context}}\\*
Corrects or adds identification of an accompanying family member/caregiver (e.g., daughter/son/wife of nephew, often with name/role) in the visit history & \ldots{} presents with mobility concerns. He is accompanied by his \edel{sister}\eadd{mother}\ldots{} & --- & 2.1\\*\arrayrulecolor{black!18}\specialrule{0.4pt}{3pt}{3pt}\arrayrulecolor{black}
Removes or shortens patient-identifying demographics (full name and/or age) for de-identification without changing clinical content & HPI: ``Jane \edel{Doe is a 37 year old female who} presents with arm pain and headache following a recent car accident\ldots{}'' & --- & 1.5\\
\end{longtable}
\vspace{-0.5\baselineskip}{\scriptsize\setlength{\parskip}{3pt}
\noindent *\,LLM denotes large language model. Text features are the interpretations generated by GPT-5.2 for each feature of the sparse autoencoder, shown in full. Each text feature is listed once, under the content area judged the best fit; other content areas lists the additional areas the text feature was assigned (text features could be assigned more than one). Percentages are of texts: feedback texts validated by an LLM judge in Panel A, and LLM edit explanations in which the text feature activated in Panel B (three per edited encounter). \par
\noindent \dag\,All 12 feedback text features are shown. Each feedback text activates exactly one text feature; percentages are of the 234 texts in which an LLM judge validated that the text raised the described issue, and sum to 100 (Table \ref{tab:feedback-themes-full} gives activation and validation counts for all 483 texts). Other includes praise-only and formatting-only feedback. Examples are verbatim, deidentified feedback texts.\par
\noindent \ddag\,Two edit text features are shown for each content area, selected by the authors as representative of that area. An edit explanation can activate up to two text features. Ten edit text features with fidelity F1 below 0.7 and two indicating that no edit was made were excluded (Table~\ref{tab:edit-themes-full}). \par
\noindent \textsuperscript{\S}\,Example edits show the scribe-generated text with text deleted by the clinician struck through in \textcolor{editdel}{orange-red} and text added by the clinician in \textcolor{editadd}{\textbf{bold blue}}; ellipses mark omitted text. Examples are deidentified.\par
}
\end{landscape}

%% file: sections/4-discussion.tex
In this large real-world deployment, clinician feedback was sparse and concentrated among a few clinicians; edits were plentiful and revealed a broader range of discrepancies; the two sources overlapped but were not interchangeable; and clinicians in the same specialty edited in distinct, recognizable ways, so edit-derived rates reflected individual clinicians as well as the AI scribe.

\paragraph{What can (and cannot) be learned from \textit{feedback}?}
Clinician feedback is the most direct source for evaluation: it explicitly states what a clinician experienced, including what edits cannot show. Praise leaves no edit, and feedback can pinpoint the source of a discrepancy, such as a specific part of the patient conversation the draft left out. An edit may add the content back, but among several additions it cannot show which one corrects the omission. However, feedback was extremely sparse, declined to near zero over time (Figure~\ref{fig:data_overview}), and came mostly from a few clinicians, which skewed its text features toward their specialties. Feedback also did not concentrate on the discrepancies clinicians rated most serious, so the effort required to submit it does not ensure that it surfaces the highest-priority problems. Passively collected in-app feedback is therefore unlikely to be a reliable stand-alone surveillance mechanism.

\paragraph{What can (and cannot) be learned from \textit{edits}?}
In contrast, edits are collected for every encounter and captured a broader range of discrepancies, but the text features derived from them are noisier. An LLM explaining an edit describes every change without a clinician's discretion of which ones matter: where the edit explanations captured the feedback, the feedback typically raised one or two issues and the explanations four or five. Edit-derived conclusions about an encounter may therefore differ from what the clinician considered important.

\paragraph{How do the two sources compare?}
The two sources overlap but are not interchangeable. Most feedback text features had an edit counterpart, but most edit text features had none (Figure \ref{fig:butterfly}B). At the content area level, exams, tests, and results and administrative context were far more common in edits than in feedback, whereas clinical history appeared at similar rates in both (Figure \ref{fig:butterfly}A). A discrepancy common in one source can be too rare in the other to emerge from automated summarization: laterality corrections appeared in 5.9\% of edit explanations but formed no feedback text feature. Any method that summarizes text at scale favors patterns that are frequent in its input, so an evaluation built on a single source inherits that source's blind spots. Used together, each source helps interpret the other: feedback indicates which of the many changes in an edit a clinician considered important, and edits show how often the problems raised in feedback occur across a more representative cohort of clinicians, most of whom never submit feedback. 

\paragraph{How much do edits reflect individual clinicians?}
Edit-derived results also reflect who is using the AI scribe. Within the same specialty, an encounter's edit text features identified its clinician well beyond specialty and calendar quarter, and most of this signal came from clinical content rather than writing style. The two kinds of edits were shaped differently: edits about clinical topics, such as dermatological diagnoses or cardiology detail, were almost entirely explained by specialty, whereas style and administrative edits, such as trimming the HPI or removing identifying details, varied most between clinicians of the same specialty, and a few high-volume clinicians could dominate specific text features.

\subsection{Limitations and Future Work}

A major limitation is the scope and volume of our data. Most specialties included only a few clinicians who used the AI scribe during the study period, so differences between specialties could not be separated from differences between individual clinicians, and we did not compare specialties with one another; continued adoption after our data cutoff may make such comparisons possible. Feedback was limited in a similar way: it was voluntary and sparse, and dominated by a few clinicians, so feedback text features may reflect those clinicians' concerns more than discrepancies common across users.

We also did not model adoption and attrition, which may be correlated with the content of the feedback and edits we analyzed. Finally, text features discovered without supervision are not structured like themes a qualitative researcher would develop: a single text feature often combines a shared topic (e.g., ``musculoskeletal'') with several operation types (e.g., ``adding or correcting''). Future methods could optimize explicitly for features consistent with standards and best practices of qualitative research.

\subsection{Implications for Implementing Systems for Monitoring and Evaluation}
Feedback and edits are complementary sources of information about AI scribe output in real deployments, but they require different effort. Edit data can be collected passively for every encounter, whereas the few clinicians who submitted feedback mostly did so when they began using the AI scribe and then stopped. For feedback to reach a useful volume, it should be requested in a more structured way, for example at scheduled times, with its downstream use made clear or participation incentivized.

Our findings also have implications for analysis. First, given the wide range of user behavior, monitoring systems based on edits should report per-clinician rates alongside pooled rates---and, when supported by data volume, per-specialty rates. 
Second, edits by themselves should not be interpreted purely as errors: style and administrative edits are largely clinician-specific preferences that are better addressed through personalization than through model-wide changes, and they should be analyzed separately from content corrections. Together with the concentration of feedback among a few clinicians, this suggests that both data sources are shaped by the heterogeneity of users; thus evaluations should treat the clinician, not only the encounter, as a unit of analysis.

Edit data are already considered a critical source for ongoing monitoring of AI scribes;\cite{garcia2026framework} our work shows what such data can reveal and how they can be placed in context with clinician feedback.

%% file: sections/5-appendix.tex
\appendix
\renewcommand{\thefigure}{S\arabic{figure}}\setcounter{figure}{0}
\renewcommand{\thetable}{S\arabic{table}}\setcounter{table}{0}

\section{Data and Cohort Details}
\label{app:data}
\paragraph{In-app feedback.} Feedback came from an extract of 50,151 AI scribe encounters in the study period. After each AI scribe encounter, clinicians could choose to enter two types of free-text feedback within the application: note feedback and patient visit summary feedback. We treated these as separate feedback texts for encounters with both. Thirty-three encounters received both types; in three of them, the two texts were identical or captured the same content with minor wording differences, and we removed the duplicate texts. The final feedback dataset contained 483 feedback texts from 453 encounters and 55 clinicians. A specialty was recorded for 448 of these encounters (98.9\%), from 53 clinicians across 33 specialties; specialty analyses of feedback are restricted to these. Across all 50,151 encounters in the feedback extract, a specialty was recorded for 49,952 (99.6\%).

\paragraph{Clinical note edits.} Edit data were collected in two extracts: an earlier one of adult encounters from June 26, 2024 to September 3, 2025, and a later one covering the whole study period and all patient ages. The edit cohort is the later extract's 50,414 encounters through October 8, 2025, plus 11 encounters found only in the earlier extract (50,425 in total). Encounters present in both extracts had identical text, and all were processed identically. For each encounter, the data contain the AI-drafted (``before'') and clinician-edited (``after'') text of each note section drafted by the AI scribe. Edits were recorded only for clinicians who were active in the electronic health record for at least 3 months before using the AI scribe and for at least 4 months after their first use, and who had at least one active half-day per week or an average of 10 clinical visits per month during the study period. An encounter was counted as edited if at least one note section had both non-empty AI-drafted and clinician-edited text that differed after removing leading and trailing whitespace. Sections missing either text were not counted, since it could not be determined whether the clinician wrote the section, deleted the AI draft, or left it unchanged. Of the 50,425 encounters in the edit cohort, 37,592 (407 clinicians, 86 specialties) had at least one changed section. Clinician and specialty were linked from the feedback extract, so the 394 edited encounters absent from it could not be matched to a clinician; a specialty was recorded for 37,017 edited encounters (98.5\%), from 401 clinicians, and specialty analyses of edits are restricted to these. The number of clinicians per specialty ranged from 1 to 71 (median 3).

\paragraph{Exclusions.} Two edit text features described no meaningful change, and ten had low fidelity (F1 $<$ 0.7; Appendix~\ref{app:sae}). We excluded the 555 encounters whose only text features described no change and a further 2,652 whose only text features were of low fidelity (alone or together with no-change text features), leaving 34,385 of 37,592 edited encounters. Edits that changed only punctuation, whitespace, or letter case (89 encounters, 0.2\%) were mostly removed by these exclusions: 85 had a no-change text feature, and 74 were excluded in total. A stricter comparison ignoring these characters would have excluded the remaining 15 encounters (0.04\% of those analyzed).

\section{Edit Explanations: Prompt and Validation}
\label{app:prompts}
\promptbox{LLM prompt for labeling of edits}{sections/prompts/labeling-of-edits.txt}{fig:prompt-labeling-of-edits}

\paragraph{Validation.} Explanations were generated with GPT-5 (three per encounter, each one to two sentences). To assess whether the explanations accurately described clinician edits, we drew a random sample of 30 edited encounters. Two annotators independently labeled each of the three explanations per encounter (90 explanations) as correct, partially correct, or incorrect, viewing the before and after texts with word-level changes highlighted. The annotators agreed on 89 of 90 explanations before discussion (98.9\%; Cohen's $\kappa$ = 0.92); disagreements were then discussed, and labels were revised where the annotators reached consensus. Of the 180 labels, 92.8\% were correct, 2.8\% partially correct, and 4.4\% incorrect. In 29 of 30 encounters, both annotators judged at least two of the three explanations correct; in the remaining encounter, both judged all three incorrect.

\section{Text-Feature Discovery and Validation}
\label{app:sae}

\begin{figure}[ht]
\centering
\includegraphics[width=\textwidth]{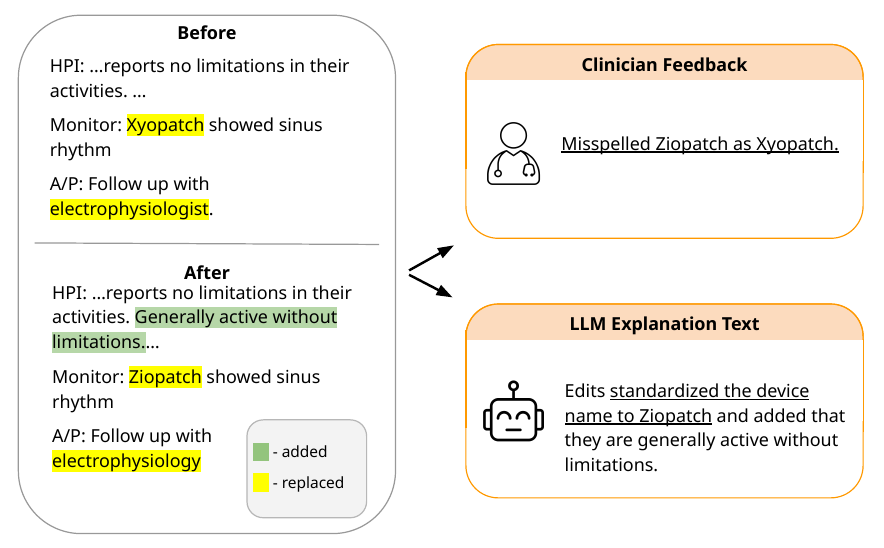}
\caption{Worked example (synthetic). A synthetic encounter showing clinician feedback, the clinician's edit to the AI-drafted note, and one of the three LLM explanations of the edit. The text is constructed for illustration and does not come from any patient record.}
\label{fig:worked-example}
\end{figure}

\paragraph{Embeddings and sparse autoencoder.} For each dataset, we embedded texts with OpenAI's \texttt{text-embedding-3-small} model and trained a sparse autoencoder (SAE) on the embeddings to learn latent features (``neurons'') corresponding to recurring patterns in the data.\cite{movva2025sparseautoencodershypothesisgeneration} The SAE was optimized with a Matryoshka training objective.\cite{bussmann2025matryoshka} For feedback texts, we used Matryoshka prefix lengths $(4, 8, 12)$ with sparsity $K=1$, so that each text activated at most one feature; for edit explanations, we used lengths $(16, 32, 64)$ with $K=2$. Explanations from the second extract and from encounters added to the cohort later were embedded with the same model and encoded with the trained SAE, without retraining. 

\paragraph{Interpretation and fidelity.} GPT-5.2 generated a natural-language interpretation of each neuron from its three highest-activating texts. To assess each interpretation, a separate model (GPT-5-mini) predicted whether each of 50 randomly sampled texts matched it, and we computed the F1 score between these predictions and the neuron's actual activations. Edit text features with F1 below 0.7 were excluded from all analyses (10 of the 62 that described a change); F1 scores for all text features are listed in Appendices~\ref{app:feedback-themes} and~\ref{app:edit-themes}.

\promptbox{LLM prompt for interpretation of SAE learned features}{sections/prompts/interpretation-of-sae-learned-features.txt}{fig:prompt-interpretation-of-sae-features}

\paragraph{Validation of feedback text features.} Because the feedback corpus was small, we checked each feedback text against its activated text feature. For each of the 483 text--feature pairs, an LLM judge (GPT-4.1-mini) assessed whether the feedback text raised the issue described by the interpretation,\cite{zheng2023judging} and a pair was validated if a majority of three independent verdicts agreed. The judge validated 234 of 483 pairs (48.4\%), from 229 encounters; per-feature precision ranged from 17\% to 83\%, and the three verdicts were unanimous for 92.5\% of texts. Texts that were not validated raised an issue that no text feature described accurately and were treated as missing rather than as raising no content area.

\paragraph{Encounter-level assignment of edit text features.} An encounter was assigned an edit text feature if it was present in at least two of the encounter's three explanations;\cite{wang2023selfconsistency} encounters with no text feature meeting this threshold were assigned the single text feature with the highest activation summed across the three explanations.

\input{appendix_b_feedback_text_features}

\newpage
\input{appendix_c_edit_text_features}

\section{Clinician Interviews}
\label{app:interviews}

To inform our understanding of the significance of discrepancies in clinical notes, we interviewed four clinicians who were active AI scribe users. We asked each clinician to classify the severity of different AI scribe errors, both with a numerical rating and with a verbal explanation.

Clinicians most consistently identified incorrect medication information (dosage, instructions, or drug name) and inaccurate assessment and plan (A/P) content as the most serious AI scribe errors; both were raised as severe in all four interviews. Laterality errors and misattribution of information (e.g., to the wrong patient or a family member) were also mentioned in all four interviews and rated moderate-to-high severity in three; interviewees described laterality errors as a safety concern that can affect downstream procedures. Omitted discussion of major procedures was highlighted as serious because of its medical-legal implications. Clinicians generally regarded incorrect information as more dangerous than missing information (stated explicitly in three of four interviews). By contrast, formatting and section-placement problems were ranked among the least serious in all four interviews, and minor omissions from the HPI were considered low severity unless they changed management.

\section{Content-Area Annotation, Matching, and Manual Review}
\label{app:matching}

\paragraph{Content-area annotation.} Three domain-expert annotators (qualitative researchers experienced in healthcare) reviewed the interpretation of each edit text feature with F1 of at least 0.7 and inductively developed broad categories describing what type of content and edit a text feature concerns. This yielded six content areas: \textit{history and symptoms}; \textit{diagnoses and assessment}; \textit{medications}; \textit{exams, tests, and results}; \textit{plans and follow-up}; and \textit{patient, encounter, and administrative context}. Two further categories of subthemes emerged: operation type (\textit{addition}; \textit{removal}; \textit{correction or modification}) and content dimension (\textit{quantification}, \textit{timing}, \textit{localization}, \textit{wording}, and \textit{other}). After the content areas were developed from the edit data, one investigator assigned each of the 12 feedback text features to the same content areas, so that both sources were described with a common vocabulary. Text features that did not concern note content were assigned no content area (``Other'' in Figure 3A).

\paragraph{Matching feedback and edit text features.} A feedback text feature and an edit text feature were matched when their descriptions referred to the same documentation problem; the match was direct when the edit text feature described the correction the feedback asked for (e.g., feedback about misnamed medications and edits correcting medication names), and partial when it described a related or narrower correction (e.g., feedback about an insufficiently detailed HPI and edits adding symptom onset dates). Feedback text features that described a general problem but listed specific examples were matched only to edit text features about either the general problem or the specific topics they named (e.g., feedback about missing history topics such as anxiety or BMI was matched to edits adding anxiety screening and obesity metrics or general history details, but not to other condition-specific history edits such as gastrointestinal workup history). Conversely, feedback text features about a specific problem could be partially matched to edit text features describing a broader correction that would include it (e.g., feedback about missing sleep schedule details was partially matched to edits expanding sleep apnea management).

Of the 10 non-praise feedback text features (the other two were praise), 3 had a direct edit counterpart, 5 had only partial counterparts, and 2 had none. Direct matches included incorrectly named medications (7.3\% of validated feedback texts; 6.6\% of edit explanations), missing obstructive sleep apnea discussion (7.3\%; 3.3\%), and missing history topics such as anxiety or weight (12.4\%; 3.7\% for depression and anxiety screening and 3.0\% for weight and BMI). Missing or incorrect discussion of surgical options (8.5\% of validated feedback texts) came almost entirely from one clinician (17 of 20 texts); risk--benefit wording was added in only one of the 13 corresponding edited encounters, possibly because such discussions were documented outside the AI-drafted sections.

\paragraph{Manual review of feedback and edit explanations.} Three annotators reviewed 100 randomly sampled encounters with both clinician feedback and edits; each encounter was reviewed independently by two annotators, who judged whether each of the three LLM explanations of the encounter's edits captured the feedback the clinician left for that encounter. At least one annotator flagged 31 encounters as having feedback not reasonably derivable from the edits alone and 24 as positive feedback, with 3 flagged under both (52 flagged overall). Of the remaining 48, both annotators agreed that at least one explanation captured the feedback in 36 (75.0\%); in a further 6, one of the two annotators judged a match; in the remaining 6, both agreed that none did. In almost all matched encounters, the issues raised in the feedback were a subset of those in the explanations: feedback typically addressed one or two issues, and the explanations four or five.

\section{Clinician-Level Analysis}
\label{app:clinician}

\subsection{Methods}

\paragraph{Predicting the clinician.} Within each specialty group, a multinomial logistic regression with 5-fold cross-validation predicted each encounter's clinician from its edit text features and calendar quarter. Because clinicians began using the AI scribe at different times and editing patterns may change over time, we report the reduction in log-loss relative to a model with calendar quarter only, in bits per encounter, pooled across groups by number of encounters. We compared this reduction with its distribution over 200 permutations in which clinician labels were shuffled among encounters within the same specialty group and quarter; all permutation tests below shuffle within specialty group and quarter for the same reason. We corrected $P$ values across groups with the Benjamini--Hochberg procedure. To separate writing style from clinical content, we repeated the analysis without the three text features related to style or administrative tasks.

\paragraph{Per-clinician tests.} We tested each clinician with at least 30 encounters against the median of their colleagues' text feature rates, using 200 permutations of clinician labels within specialty group and quarter, with Benjamini--Hochberg correction across the clinicians in each group.

\paragraph{Clustering.} To assess whether edits group by clinician without using clinician labels or text features, we clustered encounters by the content of their edit explanations. Each encounter was represented by the mean embedding of its three explanations, reduced to 50 dimensions with principal component analysis and clustered with $k$-means ($k = 20$). Within each specialty group, we measured the mutual information between cluster membership and clinician, in bits per encounter, and compared it with its distribution over 200 permutations. To check that high-volume clinicians did not drive the result, we repeated the analysis with each clinician sub-sampled to at most 200 encounters, over five repetitions.

\paragraph{Dispersion ratio.} To test whether clinicians within the same specialty used a text feature more unevenly than chance, we computed a dispersion ratio. Within each specialty group and calendar quarter, each clinician's expected count of the text feature was their number of encounters multiplied by the group's rate for that text feature. We summed the squared differences between clinicians' observed and expected counts, each divided by its binomial variance, and divided this sum by its mean over 1,000 permutations. A ratio of 1 indicates the spread expected by chance. $P$ values from the permutations were corrected with the Benjamini--Hochberg procedure.

\paragraph{Specialty share.} To measure how much of the variation between clinicians was due to their specialty, we fit a random-effects model to clinicians' rates of each text feature and content area. Each clinician's observed rate (the share of their encounters in which the text feature appeared) was modeled as the sum of an overall mean, a random effect for the clinician's specialty group, a random effect for the clinician within that group, and sampling error. Each clinician's sampling error was fixed at its binomial variance, $m(1-m)/n_c$ (with $m$ the text feature's pooled rate and $n_c$ the clinician's number of encounters), so that chance variation among clinicians with few encounters was not counted as true between-clinician variation. Specialty and clinician variances were estimated by restricted maximum likelihood, with each clinician contributing one observation regardless of encounter count. The specialty share is the specialty variance as a share of total between-clinician variance; we compared it with its distribution under 200 permutations of specialty labels across clinicians. Unlike the dispersion ratio, the specialty share compares variation between and within specialties, weights each clinician equally regardless of encounter volume, and does not account for calendar time.

\paragraph{Style versus content text features.} We compared the three style and administrative text features with the content text features on the specialty share and dispersion ratio using exact two-sided Mann--Whitney tests, Benjamini--Hochberg adjusted across the two comparisons, and report the style and administrative text features' ranks given their small number.

\subsection{Results}

Internal Medicine (54 clinicians, 10,494 encounters) and Family Medicine (25 clinicians, 7,596 encounters) accounted for 68\% of the 26,569 encounters in the 48 specialty groups. Content-area rates were similar when each clinician was weighted equally rather than by encounter volume (median difference 2.2 percentage points; rank correlation 0.96).

\begin{figure}[H]
    \centering
    \includegraphics[height=0.78\textheight,keepaspectratio]{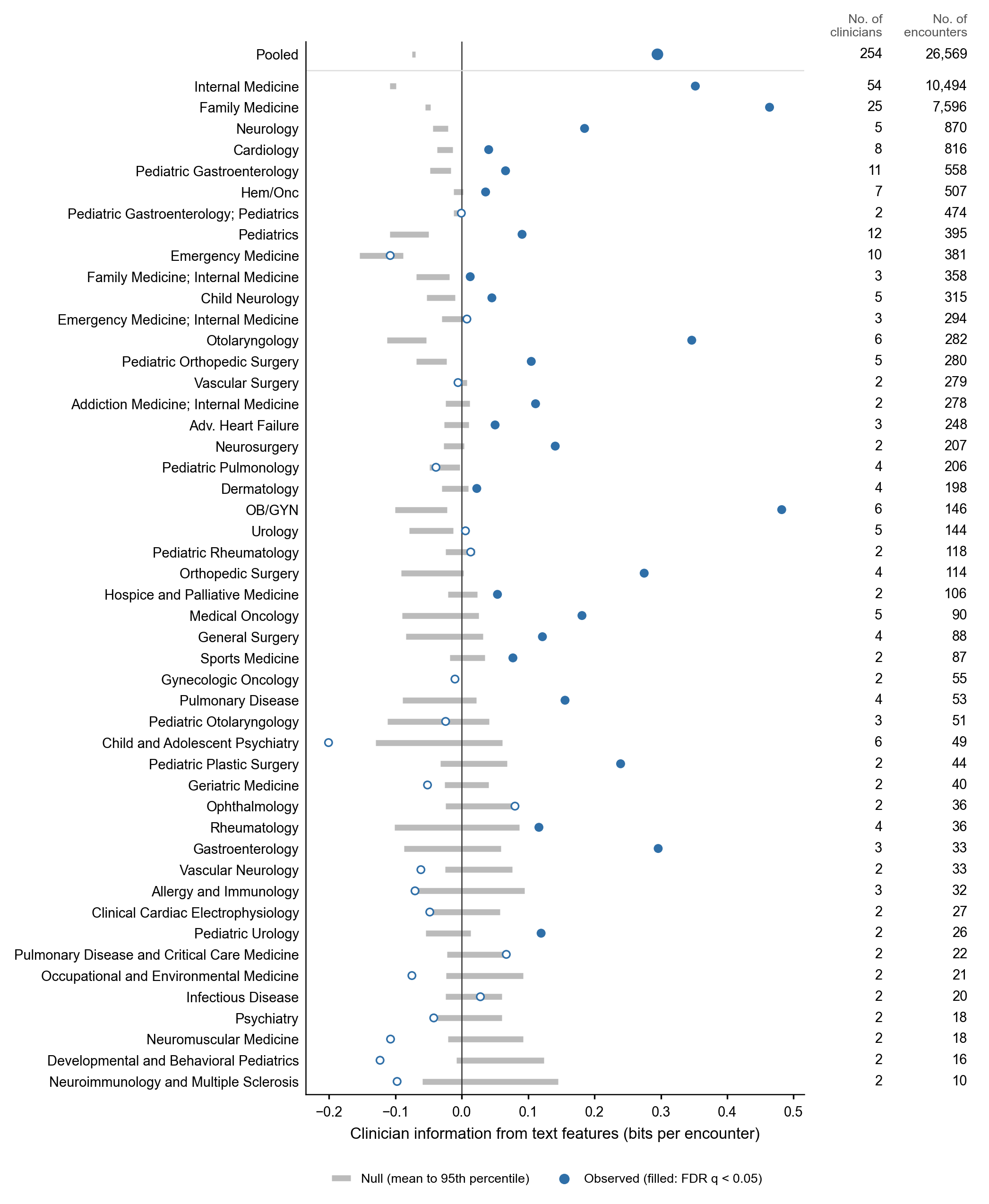}
    \caption{\textbf{Identifying Clinicians from Their Edits, All Specialty Groups.} Full version of
Figure 4A, including all 48 specialty groups. Information about the clinician gained from the 52 edit
text features beyond calendar quarter (bits per encounter), pooled and per group. Gray bars, chance
(mean to 95th percentile of permutations); filled dots, $q<0.05$.}
    \label{fig:predict-full}
\end{figure}

\paragraph{Predicting the clinician.} Figure 4A shows, for each specialty group with at least 200 edited encounters, how much edit text features improved prediction of the clinician beyond calendar quarter, compared with the gain expected by chance; all groups are shown in Figure~\ref{fig:predict-full}. In Internal Medicine, top-1 accuracy rose from 11.0\% with quarter alone to 16.8\% with text features, against a chance level of 1.9\%. Of the 22 non-significant groups, 17 had fewer than 200 encounters. Without the three style and administrative text features, the pooled gain was 0.25 bits per encounter ($P = 0.005$; significant in 24 of 48 groups), 85\% of the full gain. Compared with the median of their colleagues, 40 of 44 Internal Medicine and 8 of 16 Family Medicine clinicians with at least 30 encounters had a significantly distinct profile ($q < 0.05$).

\paragraph{Clustering.} Clustering encounters by their edit explanations, without clinician labels, gave the same conclusion: cluster membership carried 0.32 bits beyond chance per encounter about the clinician within specialty ($P = 0.005$; 0.25 bits with each clinician capped at 200 encounters). %
A few clinicians formed distinct clusters of their own, but most were spread across shared types of edit (Figure 4B--D).

\begin{figure}[H]
\centering
\includegraphics[width=\textwidth]{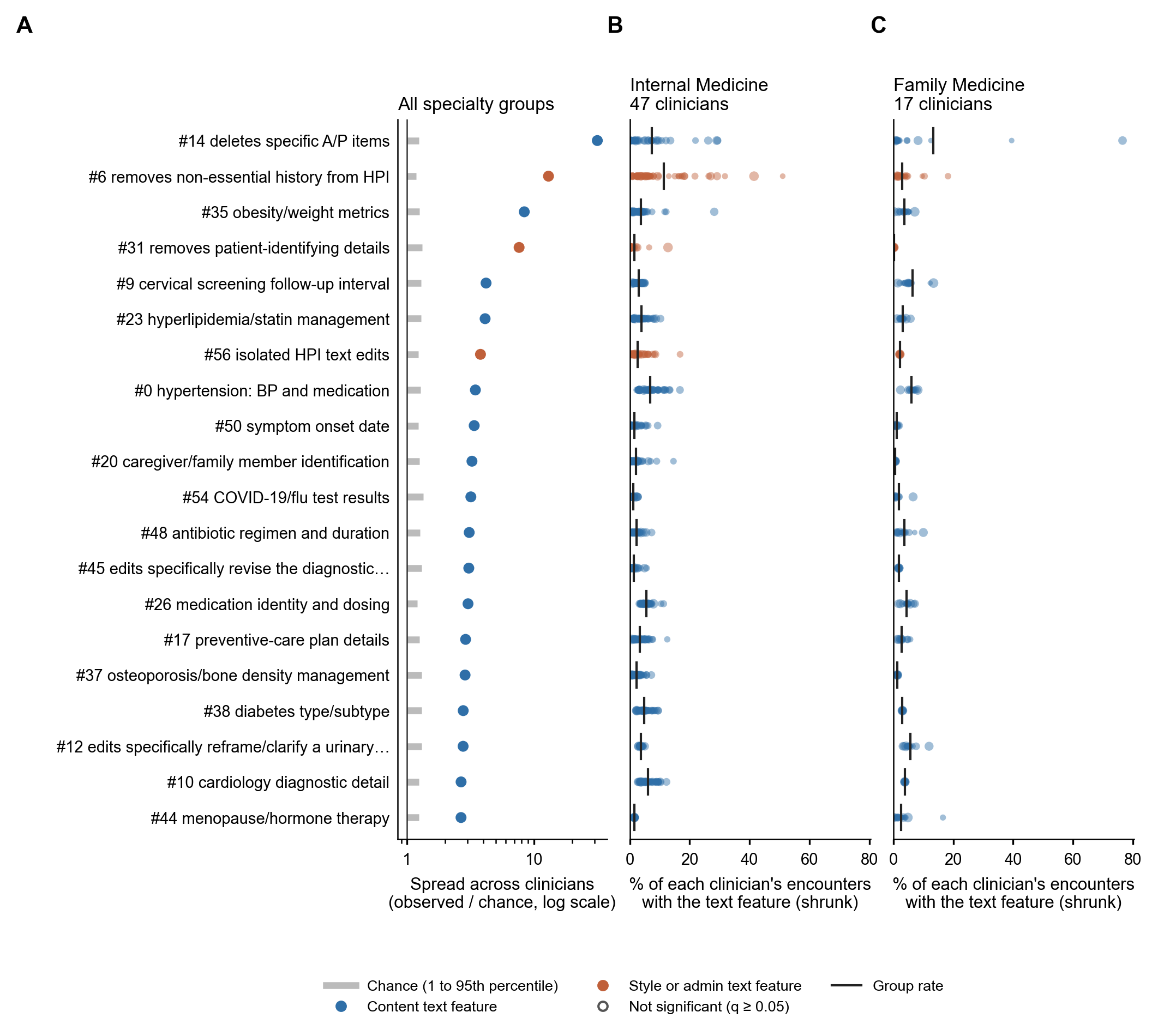}
\caption{\textbf{Text Features Used Most Unevenly by Clinicians of the Same Specialty.} Full version of Figure 4E--G. (A) The 20 text features (of those with a pooled rate of at least 1\%) varying most across
clinicians within specialty groups (observed/chance spread, log scale). (B, C) Each clinician's shrunk
rate of these text features in Internal Medicine (B; 47 clinicians) and Family Medicine (C; 17 clinicians), among clinicians with at least 20 encounters; vertical lines, group rate. Orange, style or
administrative; blue, content.}
\label{fig:clinician-supp}
\end{figure}

\paragraph{Dispersion.} Of the 52 edit text features, 45 were spread more unevenly across clinicians of the same specialty than expected by chance (Figure 4E shows the eight with the greatest dispersion; the top 20 are in Figure~\ref{fig:clinician-supp}). The most unevenly used included content edits: deletion of specific assessment-and-plan items had 32 times the chance level of dispersion, driven largely by one Family Medicine clinician who made this edit in 77\% of encounters, compared with a median of 2\% among other Family Medicine clinicians. In Internal Medicine, removal of non-essential history from the HPI ranged from 2\% of encounters for clinicians at the 10th percentile to 27\% at the 90th.

\paragraph{Specialty share.} After removing sampling noise, specialty accounted for a median of 66\% of the between-clinician variation in text feature rates (permutation chance 0\%) and 66\% in content-area rates (permutation chance 1\%). The remaining variation was between clinicians in the same specialty, which exceeded the variation between specialties in 17 of 44 text features and 2 of 6 content areas. Text features tied to clinical topics were largely specialty-driven, including musculoskeletal, depression and anxiety screening, dermatology, and neurologic exam text features (specialty share 97--98\%).

\paragraph{Style versus content.} The three style and administrative text features ranked 2nd, 4th, and 7th in dispersion among the 44 text features with a pooled rate of at least 1\% (median 7.7 vs.\ 2.3 times the chance level for content text features; exact Mann--Whitney $q = 0.009$), and their variation was not more explained by specialty than that of content text features (specialty share 52\% vs.\ 67\%, $q = 0.30$). Specialty thus mainly shaped which clinical topics were edited, while individual clinicians shaped how the note was restructured, such as removing history from the HPI and making isolated HPI edits. Because 85\% of the identifying signal remained without the style and administrative text features, clinicians' distinct profiles also extended to clinical content.

\subsection{Supplementary Figures}
\label{app:supp-figs}

\section{Statistical Analysis}
\label{app:stats}
This was a retrospective analysis of all AI scribe encounters in the study period; no formal sample size or power calculation was performed.

\paragraph{Missing data.} Missing data were rare and handled by complete-case analysis: 394 of 37,592 edited encounters (1.0\%) could not be linked to a clinician, 575 (1.5\%) had no recorded specialty, and 5 of 453 feedback encounters (1.1\%) had no recorded specialty; these encounters were excluded only from clinician- and specialty-level analyses.

\paragraph{Statistical tests.} The comparison of content-area distributions between feedback and edits (Section \ref{ssc:data_compare}) was two-sided. The overall test combined the six content areas into one statistic, the sum of squared differences in percentages, each scaled by the pooled rate's variance; per-area tests used the absolute difference in percentages. All tests used the same 10,000 within-clinician permutations. The clinician-level permutation tests were one-sided, because each tested whether an observed quantity (information gain, dispersion across clinicians, or the share of variance due to specialty) exceeded its chance level; with 200 permutations, the smallest attainable P value is 0.005. Style and content text features were compared with two-sided Mann--Whitney tests (Section \ref{app:clinician}). P values across content areas, specialty groups, clinicians, text features, or the two style--content comparisons were adjusted with the Benjamini--Hochberg procedure and are reported as q values.

\begin{table}[h]
\centering\small
\caption{Content-area percentages in feedback and edits, with within-clinician permutation tests. Feedback: 229 encounters with a validated feedback text (37 clinicians). Edits: 34,385 edited encounters. Overall difference, $P < 0.001$.}
\label{tab:area-test}
\begin{tabular}{@{}lrrrr@{}}
\toprule
Content Area & Feedback, \% & Edits, \% & Difference, points & $q$ \\
\midrule
Diagnoses and assessment & 52.0 & 88.2 & 36.3 & $<$0.001 \\
Plans and follow-up & 31.0 & 69.0 & 38.0 & $<$0.001 \\
History and symptoms & 48.0 & 47.1 & $-$0.9 & 0.93 \\
Exams, tests, and results & 10.0 & 49.3 & 39.3 & $<$0.001 \\
Medications & 12.2 & 26.0 & 13.8 & $<$0.001 \\
Patient, encounter, and administrative context & 3.5 & 15.0 & 11.5 & $<$0.001 \\
\bottomrule
\end{tabular}
\end{table}

%% file: appendix_b_feedback_text_features.tex
\clearpage
\section{Unabbreviated Feedback Text Features}
\label{app:feedback-themes}

\begingroup\small
\begin{longtable}{@{}r >{\raggedright\arraybackslash}p{7.0cm} r r r r@{}}
\caption{Unabbreviated feedback text features, LLM-judge validation, and fidelity scores. Activated: number of the 483 feedback texts in which the text feature activated (each text activates exactly one). Validated: texts in which an LLM judge (GPT-4.1-mini, majority of three) agreed that the text raised the described issue. \% of Validated is of the 234 validated texts, as in Table 1. Rows are ordered by \% of validated texts.}\label{tab:feedback-themes-full}\\
\toprule
\begin{tabular}[b]{@{}r@{}}Neuron\\ID\end{tabular} & Interpretation &
\begin{tabular}[b]{@{}r@{}}Activated,\\$n$\end{tabular} &
\begin{tabular}[b]{@{}r@{}}Validated,\\$n$\end{tabular} &
\begin{tabular}[b]{@{}r@{}}\% of\\Validated\end{tabular} &
\begin{tabular}[b]{@{}r@{}}F1\\Score\end{tabular} \\
\midrule
\endfirsthead

\caption[]{(continued)}\\
\toprule
\begin{tabular}[b]{@{}r@{}}Neuron\\ID\end{tabular} & Interpretation &
\begin{tabular}[b]{@{}r@{}}Activated,\\$n$\end{tabular} &
\begin{tabular}[b]{@{}r@{}}Validated,\\$n$\end{tabular} &
\begin{tabular}[b]{@{}r@{}}\% of\\Validated\end{tabular} &
\begin{tabular}[b]{@{}r@{}}F1\\Score\end{tabular} \\
\midrule
\endhead

\midrule
\multicolumn{6}{r@{}}{\textit{Continued on next page}}\\
\endfoot

\bottomrule
\endlastfoot
0 & complains that the HPI is missing/insufficient detail or inaccurate (key history elements omitted or disorganized) & 40 & 33 & 14.1 & 0.387 \\
5 & missing or incorrectly summarized key patient history/problem topics from the conversation (e.g., anxiety/panic, BMI/HIV, birth history, diet/long COVID) in the note & 35 & 29 & 12.4 & 0.565 \\
4 & praises the note as concise and accurate with minimal or no edits needed & 42 & 24 & 10.3 & 0.611 \\
2 & complains that HPI incorrectly contains Assessment/Plan and/or Physical Exam content (sections mixed into HPI) & 59 & 23 & 9.8 & 0.727 \\
10 & feedback about correctly writing `Restless Legs syndrome' with the plural `Legs' (including the `s') / correcting RLS expansion & 26 & 21 & 9.0 & 0.884 \\
1 & missing or incorrectly transcribed discussion of surgical options and their risks/benefits (including alternatives like no surgery and timing/age considerations) & 55 & 20 & 8.5 & 0.832 \\
6 & corrects an incorrectly named or misspelled medication/oncology drug (explicitly stating `X not Y') & 46 & 17 & 7.3 & 0.664 \\
9 & feedback notes missing or incorrectly documented obstructive sleep apnea (OSA)/sleep apnea discussion, especially absent from the A\&P section & 42 & 17 & 7.3 & 0.779 \\
8 & requests for note formatting/style changes to be more concise (e.g., less wordy, bullet points/tables/templates) rather than content accuracy corrections & 28 & 16 & 6.8 & 0.631 \\
11 & brief praise-only feedback (e.g., `Great job', `Excellent', `Outstanding') without any critique or requested corrections & 26 & 14 & 6.0 & 0.733 \\
3 & feedback about missing or insufficiently detailed sleep schedule information (sleep/wake times, time in bed, melatonin taper timing) in the note/A\&P & 36 & 12 & 5.1 & 0.739 \\
7 & complains that the after-visit summary/patient instructions are locked or uneditable, preventing correction of errors & 48 & 8 & 3.4 & 0.387 \\
\midrule
\textbf{Total} & & 483 & 234 & 100.0 & \\
\end{longtable}
\endgroup

%% file: appendix_c_edit_text_features.tex
\section{Unabbreviated Edit Text Features}
\label{app:edit-themes}

\begingroup\small
\begin{longtable}{@{}r >{\raggedright\arraybackslash}p{8.6cm} r r r@{}}
\caption{Unabbreviated edit text features and fidelity scores. Activated: number of the 112,772 distinct LLM edit explanations (three per edited encounter, 37,592 encounters; in 4 encounters two explanations were identical and counted once) in which the text feature activated; an explanation can activate up to two text features. \% of Explanations is of all 112,772 explanations, as in Table 1. Rows are ordered by \% of explanations.}\label{tab:edit-themes-full}\\
\toprule
\begin{tabular}[b]{@{}r@{}}Neuron\\ID\end{tabular} & Interpretation &
\begin{tabular}[b]{@{}r@{}}Activated,\\$n$\end{tabular} &
\begin{tabular}[b]{@{}r@{}}\% of\\Explanations\end{tabular} &
\begin{tabular}[b]{@{}r@{}}F1\\Score\end{tabular} \\
\midrule
\endfirsthead

\caption[]{(continued)}\\
\toprule
\begin{tabular}[b]{@{}r@{}}Neuron\\ID\end{tabular} & Interpretation &
\begin{tabular}[b]{@{}r@{}}Activated,\\$n$\end{tabular} &
\begin{tabular}[b]{@{}r@{}}\% of\\Explanations\end{tabular} &
\begin{tabular}[b]{@{}r@{}}F1\\Score\end{tabular} \\
\midrule
\endhead

\midrule
\multicolumn{5}{r@{}}{\textit{Continued on next page}}\\
\endfoot

\bottomrule
\endlastfoot
6 & removes nonessential demographic or past medical history details specifically from the HPI to streamline/focus it on current symptoms (often shifting history out of HPI) & 12,333 & 10.94 & 0.768 \\
3\textsuperscript{\dag} & adds structured assessment/plan content by introducing explicit problem list diagnoses plus concrete orders/action items (labs/imaging/referrals/follow-ups/paperwork) that were missing before & 10,266 & 9.10 & 0.603 \\
7 & edits focus on musculoskeletal (knee/shoulder) complaint documentation—adding or correcting orthopedic exam/imaging findings and refining the differential/plan for joint injury or pain & 9,159 & 8.12 & 0.958 \\
2\textsuperscript{\dag} & states there were no edits because the before and after texts are identical (no changes to content/structure/formatting) & 8,913 & 7.90 & 1.000 \\
10 & adds detailed cardiology-specific diagnostic clarification (arrhythmia/heart failure/structural heart disease) including cardiac imaging findings (echo/CTA/TTE) and related follow-up testing plans & 8,574 & 7.60 & 0.940 \\
14 & deletes multiple specific assessment/plan items so the after note is reduced to only generic health maintenance/follow-up (removal of detailed treatment plans, referrals, tests, or orders) & 7,768 & 6.89 & 0.980 \\
26 & corrects or clarifies medication identity and dosing/dispensing instructions (drug name, strength, frequency, quantity) without changing the overall treatment plan & 7,403 & 6.56 & 0.848 \\
15 & adds or corrects laterality/anatomic localization details in exam/imaging/procedure descriptions (e.g., bilateral/right/left, specific quadrant/location) to make findings more precise & 6,671 & 5.92 & 0.752 \\
21 & adds or corrects gastrointestinal (GI) diagnostic history/workup details (e.g., prior endoscopy/colonoscopy, H. pylori treatment/testing, calprotectin/KUB findings) to clarify the assessment and plan & 5,869 & 5.20 & 0.958 \\
11 & refines or corrects a dermatologic diagnosis label (rash/eczema/dermatitis/hyperkeratosis) by adding diagnostic specificity or distribution details without changing the core management plan & 5,562 & 4.93 & 0.918 \\
8 & edits that reframe/clarify the diagnosis and management of a cough/bronchitis/URI episode (respiratory complaint) including pulmonary exam qualifiers and cough-specific medications/inhalers & 5,455 & 4.84 & 0.980 \\
0 & hypertension-focused edits that clarify blood pressure measurement/values and adjust or specify antihypertensive medication management (e.g., losartan/amlodipine/candesartan dosing or uptitration plan) & 5,412 & 4.80 & 1.000 \\
17 & adds missing preventive-care/health-maintenance or routine follow-up planning details (e.g., vaccines, screening status, routine labs, wellness/advance directive items) to the assessment/plan section & 5,204 & 4.61 & 0.820 \\
47\textsuperscript{\dag} & streamlines/standardizes wording in the plan section by removing redundant or nonclinical coordination/administrative details without changing diagnoses, medications, or other clinical facts & 4,919 & 4.36 & 0.438 \\
32 & adds missing or corrects inaccurate physical exam/vital sign documentation (e.g., detailed exam descriptors, full BP values, laterality/grading of edema) without changing the overall diagnosis/treatment plan & 4,873 & 4.32 & 0.735 \\
16\textsuperscript{\dag} & edits primarily add/remove/clarify physical exam (PE) findings and/or vital signs documentation without changing diagnoses or treatment plans & 4,791 & 4.25 & 0.649 \\
1 & corrects or adds a more specific anatomical/diagnostic localization of a pain complaint (especially back pain) such as side, region, or ICD-style label & 4,549 & 4.03 & 0.837 \\
19 & adds or clarifies mental health screening/diagnostic content for depression/anxiety (e.g., PHQ-9/GAD-7 scores, MDD/anxiety labeling, SI mention) along with related antidepressant/SSRI treatment details & 4,186 & 3.71 & 0.980 \\
29\textsuperscript{\dag} & corrects an incorrect provider/referring physician/POA proper name (spelling or identity) without changing any clinical content & 4,107 & 3.64 & 0.675 \\
9 & adds or corrects the follow-up interval/timing for cervical cancer screening (Pap/HPV), including next due date based on prior normal results & 3,813 & 3.38 & 0.864 \\
24 & adds or expands obstructive sleep apnea (OSA) evaluation/management details (e.g., CPAP/APAP, positional therapy, oral appliance/nasal EPAP options, sleep study/testing instructions) in sleep-medicine notes & 3,728 & 3.31 & 0.980 \\
12 & edits specifically reframe/clarify a urinary tract infection (UTI/cystitis/dysuria) assessment and management plan, often tempering diagnostic certainty based on urinalysis findings and adding/adjusting urine testing (UA/culture) and empiric antibiotics (e.g., nitrofurantoin) & 3,663 & 3.25 & 1.000 \\
38 & adds/clarifies the specific diabetes type/subtype (e.g., Type 1 vs Type 2/pancreatogenic) in the clinical note & 3,437 & 3.05 & 1.000 \\
18 & corrects or clarifies the imaging follow-up plan by adding/changing MRI/CT/X-ray orders or contingencies (e.g., MRI deferred/already ordered, MRI if X-ray abnormal, scheduled CT timing) & 3,428 & 3.04 & 0.940 \\
56 & edits that only add or remove isolated HPI/history or ancillary finding text (including de-identification like removing the patient name) while explicitly stating no changes to diagnoses, treatments, procedures, exam findings, or medications & 3,406 & 3.02 & 0.755 \\
35 & adds missing obesity/weight-management objective metrics or history (e.g., baseline/current weight, BMI, percent weight loss, weight trajectory) to the note & 3,348 & 2.97 & 0.980 \\
23 & edits specifically refine hyperlipidemia management by adding/correcting lipid metrics or ASCVD risk and clarifying statin/non-statin therapy decisions (e.g., LDL value, ASCVD \%, statin initiation/contraindication, lipid clinic/PCSK9 referral) & 3,330 & 2.95 & 0.980 \\
43 & adds or corrects detailed neurologic exam documentation (e.g., cranial nerves, reflexes, strength/sensory distribution) and/or neurologic diagnostic clarification (TIA vs stroke, myelopathy/Parkinson’s) that was missing before & 3,315 & 2.94 & 1.000 \\
30 & oncology/cancer note edit that adds or removes specific cancer diagnosis/staging and systemic anticancer therapy details (e.g., metastatic ovarian cancer, lung adenocarcinoma/NSCLC, Tagrisso/osimertinib, chemo/immunotherapy options) & 3,201 & 2.84 & 1.000 \\
27 & edits add or correct ear-specific exam/procedure documentation (e.g., cerumen impaction, ear irrigation/lavage results, tympanic membrane findings) and related ENT/audiology referral details & 3,176 & 2.82 & 1.000 \\
25\textsuperscript{\dag} & corrects/clarifies hepatitis B (often Twinrix Hep A/B) vaccination status and booster schedule, including removing/adjusting an incorrect claim of no prior Hep B vaccination & 2,990 & 2.65 & 0.684 \\
60\textsuperscript{\dag} & edits primarily adjust or standardize patient counseling language/terminology (e.g., rephrasing/condensing counseling, changing counseling topic labels like smoking→vaping) without changing diagnoses, meds, or exam findings & 2,869 & 2.54 & 0.587 \\
40\textsuperscript{\dag} & edit corrects or refines a single diagnosis/symptom label by adding specificity or uncertainty (e.g., subtype, borderline vs definite, specific agent) without changing other note content & 2,815 & 2.50 & 0.603 \\
13 & adds or corrects foot/toe-specific anatomical localization or exam findings (e.g., bunions, MTP joints, laterality, plantar fasciitis footwear details) in the clinical note & 2,767 & 2.45 & 0.980 \\
44 & edits add/clarify menopause- or gender-related hormone therapy (HRT) diagnosis/plan details, including specific estrogen/progesterone regimen wording or dosing & 2,551 & 2.26 & 0.980 \\
36\textsuperscript{\dag} & edits involve removing or omitting previously documented treatment-plan/management details (medications, dosing, follow-up or counseling) from the note rather than only adding/clarifying them & 2,502 & 2.22 & 0.397 \\
50 & adds or corrects a specific date/timeframe for symptom or event onset (temporal detail clarification) & 2,492 & 2.21 & 0.810 \\
5 & corrects or adds details about a steroid/cortisone injection (e.g., response, date/timing, injected steroid name/dose, or associated steroid taper/monitoring) & 2,464 & 2.18 & 1.000 \\
46 & corrects or clarifies a headache/migraine diagnosis subtype or history (e.g., chronic vs episodic migraine, status migrainosus vs migraine history, hemiplegic vs hemicrania continua, possible cluster headache) & 2,458 & 2.18 & 0.960 \\
48 & adds or clarifies the specific antibiotic regimen (named antibiotic and explicit duration/total course) in the treatment plan & 2,343 & 2.08 & 0.889 \\
20 & corrects or adds identification of an accompanying family member/caregiver (e.g., daughter/son/wife of nephew, often with name/role) in the visit history & 2,339 & 2.07 & 0.940 \\
52\textsuperscript{\dag} & corrects or specifies the encounter/visit context (e.g., follow-up vs establish-care, or follow-up modality/location) without changing other clinical content & 2,216 & 1.97 & 0.611 \\
4 & adds or clarifies thyroid-related diagnosis/monitoring details (e.g., hypothyroidism/thyroid nodules, TSH/free T4 values, levothyroxine dosing, thyroid ultrasound/TSH follow-up plan) & 2,088 & 1.85 & 0.980 \\
39 & adds or corrects iron-deficiency anemia evaluation details by specifying iron study labs (especially ferritin and/or transferrin saturation) and related follow-up management (e.g., stop iron, consider HFE testing/EGD) & 2,054 & 1.82 & 0.837 \\
22 & edits specifically revise dizziness/vertigo documentation by adding or changing the differential/diagnosis between BPPV and orthostatic causes (often referencing Dix-Hallpike or orthostatic vitals) and adjusting the associated management plan accordingly & 2,044 & 1.81 & 0.810 \\
63 & correction/addition of chronic kidney disease status or staging (e.g., CKD 3a/3b, AKI on CKD, CKD on hemodialysis) with related renal function metrics/follow-up labs & 2,004 & 1.78 & 1.000 \\
41 & adds or clarifies immediate wound-care procedure details for a laceration visit (e.g., irrigation/cleansing method, hemostasis status, dermabond/sutures, dressing with antibiotic ointment/gauze/bandage, and return precautions) & 1,923 & 1.71 & 0.980 \\
57\textsuperscript{\dag} & clarifies or corrects specialty referral orders/destinations/logistics (who/where/how/urgency) in the treatment plan & 1,911 & 1.69 & 0.611 \\
55 & adds or standardizes pregnancy/obstetric (G/P, gestational age, IVF) and peripartum delivery/postpartum cardiology management guidance (e.g., NSAID permissibility, SBE prophylaxis, telemetry/ICU expectations) & 1,681 & 1.49 & 0.980 \\
31 & removes or shortens patient-identifying demographics (full name and/or age) for de-identification without changing clinical content & 1,668 & 1.48 & 0.900 \\
53 & corrects or adds genetic testing information (gene/variant nomenclature, VUS details, inheritance counseling, or interpretation of genetic test results) & 1,652 & 1.46 & 0.958 \\
58 & edits specifically address allergy/urticaria/anaphylaxis content by adding, clarifying, or removing allergic rhinitis/antihistamine (cetirizine/Allegra) or intranasal steroid (Flonase) management details & 1,492 & 1.32 & 0.980 \\
37 & adds or clarifies osteoporosis bone density assessment details (DEXA T-scores/severity classification or fracture risk) along with a specific osteoporosis medication/supplement plan (e.g., alendronate/Fosamax, anabolic therapy, calcium/vitamin D) & 1,471 & 1.30 & 0.958 \\
45 & edits specifically revise the diagnostic impression/management for sore throat/pharyngitis by incorporating strep vs viral evaluation (e.g., rapid strep results, culture follow-up, strep confirmation, antibiotic vs supportive care) and related differential/safety exclusions & 1,390 & 1.23 & 0.936 \\
59 & adds/clarifies opioid use disorder (OUD) or opioid misuse status and updates opioid/MOUD management plan (e.g., methadone/oxycodone discontinuation, Suboxone/buprenorphine continuation or initiation) & 1,367 & 1.21 & 1.000 \\
34 & edits clarify or correct documentation of palpitations/tachycardia (sinus rhythm/HR on ECG, symptom frequency or severity) and add related reassurance or evaluation plan for tachycardia & 1,276 & 1.13 & 0.838 \\
51 & edits specifically revise gabapentin/pregabalin (gabapentinoid) management—clarifying or changing whether to continue/stop/switch and adding explicit dosing/titration details & 1,259 & 1.12 & 0.889 \\
33 & edits involve clarifying, correcting, or initiating the weight-loss medication Zepbound (tirzepatide), including standardizing its name and/or adjusting its dose/coverage details & 1,193 & 1.06 & 0.980 \\
54 & adds or updates COVID-19 and/or influenza test results to explicitly document they are negative (often correcting from pending or removing planned testing) & 1,180 & 1.05 & 1.000 \\
49 & edits specifically refine or clarify Restless Legs Syndrome (RLS) vs Periodic Limb Movement Disorder (PLMS/PLMD) diagnosis and management (often adding iron/magnesium dosing or sleep-study workup) & 865 & 0.77 & 0.980 \\
62 & edits involving IUD-related contraception management (IUD removal/placement/status) and associated birth control medication plan changes & 816 & 0.72 & 1.000 \\
42 & edits specifically involve vulvovaginal yeast/BV management with antifungal or metronidazole therapy (e.g., fluconazole/Diflucan/nystatin/Monistat/metrogel), including adding/clarifying/removing these diagnoses or medication plans & 786 & 0.70 & 0.940 \\
61 & edits specifically add, clarify, or remove an alopecia/hair loss diagnosis and its associated management details (e.g., minoxidil/finasteride/Propecia, hair loss workup or plan) & 402 & 0.36 & 0.980 \\
28\textsuperscript{\dag} & states that the before and after texts are identical, so no edits/changes can be identified or categorized & 357 & 0.32 & 0.980 \\
\end{longtable}
\vspace{-0.5\baselineskip}
{\footnotesize \textsuperscript{\dag}Excluded from analysis: fidelity F1 below 0.7 (features 3, 16, 25, 29, 36, 40, 47, 52, 57, 60) or no edit made (features 2, 28).\par}
\endgroup